\ifdefined\pdfsuppressptexinfo\pdfsuppressptexinfo=15\relax\fi
\documentclass[conference]{IEEEtran}
\usepackage{marvosym}
\IEEEoverridecommandlockouts

\usepackage{diagbox}
\usepackage{amsmath,amsfonts}
\usepackage[normalem]{ulem}
\usepackage[caption=false]{subfig}
\usepackage{dirtree}
\usepackage{booktabs}
\usepackage{makecell}
\usepackage{xcolor}
\usepackage[most]{tcolorbox}
\usepackage{enumitem}
\usepackage{etoolbox}
\usepackage{fontawesome5}
\usepackage{caption}

\selectcolormodel{rgb}
\AtBeginEnvironment{figure}{\selectcolormodel{rgb}}
\AtBeginEnvironment{tcolorbox}{\selectcolormodel{rgb}}

\usepackage{colortbl}

\usepackage{xurl}
\definecolor{mylightgray}{gray}{0.9}

\usepackage{comment}
\usepackage{xspace}
\usepackage{listings}
\usepackage{tikz}
\usetikzlibrary{fit,positioning,arrows.meta,tikzmark,calc}
\usepackage{fontawesome5}  
\usepackage{multirow}
\usepackage{pgfplots}
\usepgfplotslibrary{groupplots}

\newcommand{\ballnumber}[1]{\tikz[baseline=(myanchor.base)] \node[circle,fill=.,inner sep=1pt] (myanchor) {\color{-.}\bfseries\footnotesize #1};}

\usepackage{pifont}
\newcommand{\cmark}{\ding{51}}
\newcommand{\xmark}{\ding{55}}
\newtheorem{definition}{Definition}
\usepackage{graphicx,tabularx}

\definecolor{myblue}{RGB}{4,11,170}
\tcbset{
  mybox/.style={
    enhanced, breakable,
    colback=myblue!5!white,
    colframe=myblue!70!black,
    colbacktitle=myblue!85!black,
    coltitle=white,
    fonttitle=\bfseries,
    title={#1},
    boxrule=0.8pt, arc=2mm,
    top=1mm, bottom=1mm, left=1mm, right=1mm
  }
}
\usepackage{filecontents}

\providecommand{\pGit}{{\sc CI1}\xspace}
\providecommand{\pGitZero}{{\sc CH1}\xspace}
\providecommand{\pForge}{{\sc CI2}\xspace}

\providecommand{\pGite}{{\sc CI3}\xspace}

\providecommand{\pCircleci}{{\sc CI4}\xspace}
\providecommand{\pTravisCI}{{\sc CI5}\xspace}
\providecommand{\pTeamCity}{{\sc CI6}\xspace}

\begin{document}

\title{ciDoS: Denial of Continuous Integration Service}

\author{
\IEEEauthorblockN{
Md Rizwanul Haque\textsuperscript{$\star$},
Yibo Wang\IEEEauthorrefmark{2}\textsuperscript{$\star$},
Yuxuan Zhou\textsuperscript{$\star$},
Jiaqi Chen,
Sourav Majumdar\IEEEauthorrefmark{2},
Xing Gao\IEEEauthorrefmark{3},
Yuzhe Tang\textsuperscript{\Letter}
}
\IEEEauthorblockA{Syracuse University, {\{mhaque04, yzhou168, jchen217, ytang100\}}@syr.edu}
\IEEEauthorblockA{\IEEEauthorrefmark{2}University of Wyoming, ywang34@uwyo.edu}
\IEEEauthorblockA{\IEEEauthorrefmark{3}University of Delaware, xgao@udel.edu}
\thanks{\textsuperscript{$\star$} These authors contributed equally to this work and are listed in alphabetical order.}
\thanks{\textsuperscript{\Letter} Corresponding author.}
}

\maketitle

\begin{abstract}
This paper presents the first security analysis of continuous integration (CI) platforms under denial-of-service vectors (ciDoS). The key observation is that as part of the open and collaborative software development-and-operations ecosystem (DevOps), CI platforms allow speculative code execution on shared host, with code submitted from untrusted non-collaborators, which opens the door to DoS attacks.

We examine a range of controllable ciDoS attack designs, exploiting corner-case mechanisms such as PR synchronization and in-workflow invocation, and evading protections through strategies such as returning contributors. We further make the attacks cost-efficient by modeling CI-platform rate limits and solving a linear optimization problem. Our evaluation shows that the proposed attacks are highly effective at low costs across leading CI platforms. We further discuss security implication and the defense design space across system layers.
\end{abstract}

\newcommand{\ignore}[1]{}
%\ignore{}

\definecolor{mymauve}{rgb}{0.88, 0.69, 1.0}

\definecolor{mygreen}{rgb}{0,0.6,0}
\lstset{ %
  backgroundcolor=\color{white},   % choose the background color; you must add \usepackage{color} or \usepackage{xcolor}
  %basicstyle=\footnotesize\ttfamily,        % the size of the fonts that are used for the code
  basicstyle=\scriptsize\ttfamily,        % the size of the fonts that are used for the code
  breakatwhitespace=false,         % sets if automatic breaks should only happen at whitespace
  breaklines=true,                 % sets automatic line breaking
  captionpos=b,                    % sets the caption-position to bottom
  commentstyle=\color{mygreen},    % comment style
  deletekeywords={...},            % if you want to delete keywords from the given language
  escapeinside={\%*}{*)},          % if you want to add LaTeX within your code
  extendedchars=true,              % lets you use non-ASCII characters; for 8-bits encodings only, does not work with UTF-8
  %frame=single,                    % adds a frame around the code
  keepspaces=true,                 % keeps spaces in text, useful for keeping indentation of code (possibly needs columns=flexible)
  keywordstyle=\color{blue},       % keyword style
  language=Java,                 % the language of the code
  morekeywords={*,...},            % if you want to add more keywords to the set
  numbers=left,                    % where to put the line-numbers; possible values are (none, left, right)
  numbersep=5pt,                   % how far the line-numbers are from the code
  numberstyle=\scriptsize\color{black}, % the style that is used for the line-numbers
  rulecolor=\color{black},         % if not set, the frame-color may be changed on line-breaks within not-black text (e.g. comments (green here))
  showspaces=false,                % show spaces everywhere adding particular underscores; it overrides 'showstringspaces'
  showstringspaces=false,          % underline spaces within strings only
  showtabs=false,                  % show tabs within strings adding particular underscores
  stepnumber=1,                    % the step between two line-numbers. If it's 1, each line will be numbered
  stringstyle=\color{mymauve},     % string literal style
  tabsize=2,                       % sets default tabsize to 2 spaces
  title=\lstname,                  % show the filename of files included with \lstinputlisting; also try caption instead of title
  moredelim=[is][\bf]{*}{*},
}

\definecolor{DarkGreen}{RGB}{50,130,80}
%\colorlet{red}{black}   \colorlet{blue}{black} 
\colorlet{teal}{black}\colorlet{magenta}{black} \colorlet{violet}{black} \colorlet{orange}{black}  
%\colorlet{green}{DarkGreen} 
 \colorlet{green}{black}
\definecolor{tikzgreen}{RGB}{0, 153, 0}

\lstdefinestyle{mystyle}{
    backgroundcolor=\color{backcolour},   
    commentstyle=\color{codegreen},
    keywordstyle=\color{codepurple},
    numberstyle=\numberstyle,
    stringstyle=\color{blue},
    basicstyle=\footnotesize\ttfamily,
    breakatwhitespace=false,
    breaklines=true,
    captionpos=b,
    keepspaces=true,
    numbers=left,
    numbersep=10pt,
    showspaces=false,
    showstringspaces=false,
    showtabs=false,
}
\lstset{style=mystyle}

\newcommand\numberstyle[1]{%
    \footnotesize
    \color{codegray}%
    \ttfamily
    \ifnum#1<10 0\fi#1 |%
}

\definecolor{mygreen}{rgb}{0,0.6,0}
\lstset{ %
  backgroundcolor=\color{white},   % choose the background color; you must add \usepackage{color} or \usepackage{xcolor}
  %basicstyle=\footnotesize\ttfamily,        % the size of the fonts that are used for the code
  basicstyle=\scriptsize\ttfamily,        % the size of the fonts that are used for the code
  breakatwhitespace=false,         % sets if automatic breaks should only happen at whitespace
  breaklines=true,                 % sets automatic line breaking
  captionpos=b,                    % sets the caption-position to bottom
  commentstyle=\color{mygreen},    % comment style
  deletekeywords={...},            % if you want to delete keywords from the given language
  escapeinside={(*}{*)},          % if you want to add LaTeX within your code
  extendedchars=true,              % lets you use non-ASCII characters; for 8-bits encodings only, does not work with UTF-8
  %frame=single,                    % adds a frame around the code
  keepspaces=false,                 % keeps spaces in text, useful for keeping indentation of code (possibly needs columns=flexible)
  keywordstyle=\color{blue},       % keyword style
  language=Java,                 % the language of the code
  morekeywords={*,...},            % if you want to add more keywords to the set
  numbers=left,                    % where to put the line-numbers; possible values are (none, left, right)
  numbersep=5pt,                   % how far the line-numbers are from the code
  numberstyle=\scriptsize\color{black}, % the style that is used for the line-numbers
  rulecolor=\color{black},         % if not set, the frame-color may be changed on line-breaks within not-black text (e.g. comments (green here))
  showspaces=false,                % show spaces everywhere adding particular underscores; it overrides 'showstringspaces'
  showstringspaces=false,          % underline spaces within strings only
  showtabs=false,                  % show tabs within strings adding particular underscores
  stepnumber=1,                    % the step between two line-numbers. If it's 1, each line will be numbered
  stringstyle=\color{purple},     % string literal style
  tabsize=2,                       % sets default tabsize to 2 spaces
  title=\lstname,                  % show the filename of files included with \lstinputlisting; also try caption instead of title
  moredelim=[is][\bf]{*}{*},
}

\definecolor{codegreen}{rgb}{0,0.6,0}
\definecolor{codegray}{rgb}{0.5,0.5,0.5}
\definecolor{codepurple}{HTML}{C42043}
\definecolor{backcolour}{HTML}{F2F2F2}
%\definecolor{bookColor}{cmyk}{0,0,0,0.90}  
%\color{bookColor}
%
%\lstset{upquote=true}
%
%

%### Intro to CI
\section{Introduction}

Today, in collaborative open-source software ecosystems, Continuous Integration (CI) automates software build, testing, and deployment pipelines and has become a cornerstone of the ecosystem. In practice, major Code Hosting Platforms (CHPs) such as GitHub~\cite{github2025} and GitLab~\cite{gitlab2025} have integrated CI functionality into their environments. Additionally, standalone and third-party CI providers such as CircleCI~\cite{circleci2025home} and Travis CI~\cite{travisci2025home} offer integration with various CHPs. Industry surveys, such as the ``State of DevOps Report'' by DORA~\cite{dora2025state}, indicate that CI adoption can improve software delivery performance by up to $50\%$.

\noindent{\bf Problem}:
A reliable CI service is critical for timely software integration and downstream delivery. Denial of CI services, ciDoS as we coin it, can stall code releases, delay deployment of security patches, and increase end-user exposure to known vulnerabilities. Such harm can motivate a wide range of attackers in practice, such as blackhats seeking to keep victim software users on unpatched code, or CI providers disrupting a competing rival and steal its customers.

The existing literature has covered the security of CI services, including vulnerable or exploitable CI workflows~\cite{koishybayev2022characterizing,muralee2023argus,gu2024more} (e.g., improper permission usage, plaintext secrets, incorrect handling of secrets, insecure triggers, and related misconfigurations) and insecure infrastructures (e.g., weak exploitable isolation in CI-workflow execution~\cite{gu2023continuous,li2024toward}). 
Unfortunately, CI service reliability under denial-of-service attacks or ciDoS remains a largely uncharted territory.

This work presents the first systematic security analysis of leading CI platforms under ciDoS, including \pGit, \pForge, \pGite, and \pCircleci. The target attacks to examine are {\it asymmetric DoS}, 
a highly practical attack vector in which the adversary expends low or even zero effort to inflict disproportionately high damage. 

\noindent{\bf 
Attack designs}:
Our threat model considers a victim repository and a non-collaborator adversary who does not have collaborator or owner permissions to the repository. The adversary can send ``open'' requests to the repository, such as issues or pull requests, without them being approved. The adversary's goal is to cause resource exhaustion on the hosting CI platform and delay or prevent the execution of normal CI jobs, ultimately blocking the associated code patches from being merged or deployed.

Conceptually, one can design attacks to approach the above ciDoS goal in two phases: first controlling the victim repository through the insertion of resource-intensive code (in pull request $q_1$), and then flooding the underlying CI platform with jobs executing that code (in pull requests $\{q_2\}$).
%Here, code is inserted into an {\it open}, unapproved pull request, which fundamentally differs from existing code-injection attacks~\cite{koishybayev2022characterizing,muralee2023argus} that inject code into {\it merged} files in repositories. 
Notably, the pull requests trigger code execution {\it before} approval decision, which makes the PR-job execution {\it speculative} on forked repositories or states. Thus, such speculative execution does not update or damage the original repository, but its computational load is misused here in ciDoS to inflict resource exhaustion.
This attack pattern differs from those of existing code-injection attacks~\cite{koishybayev2022characterizing,muralee2023argus}, where malicious code needs to be inserted into post-approval {\it merged} files, and damage is inflicted on the original repository (rather than the forked repository) through state pollution or secret leakage.
\ignore{
Notably, code is inserted into {\it open}, unapproved pull requests, and damage is inflicted in the form of resource exhaustion by the {\it speculative} code execution\footnote{Here, speculative execution refers to that code is executed by updating the forked repository without state-updating the original repository.} these pull requests trigger.
This is a different pattern from existing code-injection attacks~\cite{koishybayev2022characterizing,muralee2023argus} where code is injected into {\it merged} files in the target repository, and damage is inflicted by {\it non-speculative} code execution and the associated malicious state updates on the original repository.
}
Furthermore, the two attacks manifest in different ``workflow-file'' patterns, as described in \S~\ref{sec:cidos:define}.

%The root cause of the former lies in the design flaws of underlying CI platforms (whether to execute code in open requests), whereas the latter arises from vulnerabilities in workflow files.

Naively materializing the control-and-flood design on real-world platforms could result in uncontrollable and expensive attacks. We propose non-trivial attack strategies to bypass the limitations.

First, CI jobs may be scheduled non-deterministically, so malicious jobs cannot reliably block normal jobs, leading to uncontrollable attacks. 
To avoid them,  we characterize job scheduling strategies across leading CIPs and identify deterministic scheduling behaviors that are triggered by PR-sync (pull-request synchronization), a mechanism that continuously propagates repository updates to an open PR {\it after} it has been submitted. For instance, on \pGit, where jobs triggered directly by PRs are scheduled non-deterministically, we find that jobs triggered by PR-sync are scheduled deterministically, making attacks more controllable.

Second, on some platforms,\footnote{We hide the specific name of such platforms to protect their anonymity.} code updated in $q_1$ can not be executed in $q_2$, unless $q_1$ is submitted by a returning contributor, that is, a user with at least one prior PR approved by the victim repository.
%~\cite{Patterson2021GitHubActionsUpdate}. 
To bypass this restriction, we propose that the adversary mine the repository's PR history and adaptively submit a seemingly benign PR (denoted $q_0$) to gain initial trust, before launching the attack in $q_1$ and $q_2$. Such benign PRs can be crafted to provide utility, such as fixing typos or broken links (\S~\ref{sec:attack:a3}). 

Third, on \pGite, code in $q_1$ can be executed only if the code update is placed in an executable file rather than in the workflow file. Our attacks therefore  adaptively target such vulnerable workflow files invoking executable files.

Finally, unlike conventional DoS attacks that saturate {\it hardware resources}, this work saturates application-level resource constraints, notably rate limits, to minimize attack costs. Today's CI platforms enforce various rate limits in job execution, such as the maximum number of concurrent jobs and the maximum time a job can stay in the queue. We then formulate a linear optimization problem that incorporates these rate-limit constraints, with the objective of maximizing the resource-consumption rate to reach resource exhaustion as quickly as possible 
(\S~\ref{sec:phase2:flood}).

\ignore{
Finally, conventional DoS vectors that aim to saturate shared {\it hardware resources}
%\cite{XXX7}
 are inefficient, because high-value repositories are typically hosted on powerful machines that are difficult to saturate.
We propose minimizing the attack cost by establishing a resource model and formulating a linear optimization problem. Specifically, we characterize the rate limits enforced by CI job-execution platforms, including the maximum number of concurrent jobs and the longest time a job can remain buffered in the queue. We then formulate a linear optimization problem in which the constraints are derived from these rate limits, and the objective is to maximize the resource-consumption rate and reach an exhausted state as quickly as possible (\S~\ref{sec:phase2:flood}).
}

\noindent{\bf Evaluation}:
Using synthetic repositories on CHPs and CIPs, we conduct an end-to-end evaluation of the proposed control-and-flood attacks. The results show that on all tested platforms, the attacks can effectively delay victim jobs by arbitrary durations (e.g., $6$ hours) or even cause them to be dropped. On \pGit, $80$ adversarial jobs suffice to permanently drop victim jobs.

We evaluate the effectiveness of the proposed evasion of restrictions on first-time contributors on \pGitZero. We conduct a passive measurement study to detect victim repositories where exploitable PRs, such as those fixing typos or URLs, have ever been merged. The results show that such risky approval behavior is common in practice. For instance, the percentages of repository owners on \pGitZero who have approved typo-fixing and link-fixing PRs are $92.6\%$ and $83.8\%$, respectively. These repositories are found to be vulnerable to ciDoS attacks.

\ignore{
\noindent{\bf Defenses}:
%We propose multiple defensive mechanisms by patching the underlying platforms, including reputation-based job triggering and preemptive job execution, and discuss their security–utility trade-offs. Additionally, w
We propose retrofitable defenses by detecting vulnerabilities in workflow files. Unlike prior workflow analysis tools for code-injection detection (e.g., Argus~\cite{muralee2023argus}), which taint data flow through actions but not within shell scripts, ciDoS detection introduces a new challenge: tracking tainted data flow inside shell scripts (see example in \S~\ref{sec:defense:2:method}).

We implement a workflow-analysis tool using ciDoS-customized CodeQL queries~\cite{me:codeql}. Using a small dataset of real-world workflows with manually labeled ground truth, our tool achieves a $0.65\%$ false-positive rate and a zero false-negative rate. A large-scale measurement study further reveals that among $1.71$ million workflow files on \pGitZero, $14.7\%$ are exploitable under our ciDoS attacks.
}

We further discuss security implication of this work and the defense design space  across system layers (\S~\ref{sec:defense}).

\noindent{\bf Contributions} of this paper are as follows.

\vspace{2pt}\noindent$\bullet$\textit{
New security problem:} 
This paper presents the first security analysis of continuous integration (CI) platforms under denial-of-service vectors (ciDoS), introducing both attacks and defenses. Studying ciDoS poses a different security-research problem from existing code-injection attacks~\cite{koishybayev2022characterizing,muralee2023argus} in attack designs and exploited causes.

\vspace{2pt}\noindent$\bullet$\textit{
Non-trivial attack designs:}
This paper examines cross-layer designs for constructing ciDoS attacks by 1) exploring or evading platform-layer features, such as PR synchronization and returning contributors, and 2) exploring application-layer workflow-file designs, such as in-workflow invocation. The exploition allows a non-collaborator account to ``control'' the victim repository, or enabling its adversarial PRs to trigger job execution. 

It designs cost-asymmetric attacks by modeling CI's shared-execution platforms, particularly their rate limits, and constructing attacks by solving a linear optimization problem.

Evaluation shows that the proposed attacks are highly controllable and effective at low cost across leading CI platforms, including \pGit, \pForge, \pGite, and \pCircleci.

\ignore{
\vspace{2pt}\noindent$\bullet$\textit{
Vulnerability detection:}
We propose workflow-analysis techniques to detect ciDoS vulnerabilities in workflow files; vulnerability detection is critical for both risk mitigation and large-scale measurement. We formulate and implement our detection methods as customized CodeQL queries~\cite{me:codeql} on workflows.
}
\ignore{
Based on this detector, our measurement study finds that $14.7\%$ of the $1.71$ million workflows on \pGitZero analyzed are vulnerable to ciDoS attacks.
}

\section{Background}

\noindent{\bf Code Hosting Platforms (CHP)} host open-source code repositories on behalf of repository owners. A shared repository often has a team of privileged users beyond the owners, called collaborators.

Data stored in an open-source repository, including code and configuration files, is publicly readable by any user and directly updatable by collaborators and owners. Collaborators can push their file changes (e.g., changes in code or data) in the form of a \texttt{commit} to the hosted repository, which is often automatically accepted. Formally, collaborator $C$ sends request $C.\texttt{commit}(repoB,u)$ to update file $u$ in repository $repoB$.

A non-collaborator can also update an open-source repository.
Unlike collaborators' \texttt{commit}, non-collaborators' file changes in pull requests do not automatically take effect and often require approval from the repository owner (e.g., the owner of $repoB$).

\noindent{\bf 
Continuous Integration or CI} operates on top of a CHP. The purpose of CI is to automate the build, test, and integration of code changes (and data changes) in the code repository hosted in the CHP. It functions as a ``stored procedure'' of the repository, triggered by external events the repository receives, such as \texttt{commit} and \textsc{PR}.

A CI \emph{workflow} file specifies which events \emph{trigger} a workflow and which \emph{jobs} run in response. For example, a repository can run a build whenever a contributor pushes changes to the main branch. Each job runs on a runner and consists of an ordered sequence of \emph{steps}. A step can invoke a reusable action or execute a shell command.

The underlying system architecture is illustrated in Figure~\ref{fig:threatmodel}: CHP is responsible for registering workflow files, monitoring events, and scheduling jobs by assigning them to either a {\it buffer queue} or an active {\it runner}.
A runner is typically a process in a virtual machine, and multiple runners can execute jobs concurrently.
The infrastructure responsible for CI job execution, including concurrent runners and the buffer queue, is referred to as the Continuous Integration Platform (CIP).
The CIP can operate locally on repository owners' machines (e.g., \pCircleci) or be managed by a remote service tied to the underlying CHP (e.g., \pGitZero).

Some CI platforms store workflow definitions as YAML files in a designated directory. Workflows can respond to pushes or pull requests, or run on a schedule.

\noindent\textbf{Automatic cancellation.}
On \pGit{}, a concurrency policy determines which jobs can run simultaneously. A shared identifier groups jobs subject to the same policy. When a PR update triggers a new job, the policy can cancel earlier jobs for the same PR in that group before the new job starts.
Our workflow analysis considers automatic cancellation because it can mitigate attack variants that require both PR-sync and IWI (Definition~\ref{def:iwi}). It does not mitigate Attack A2 when opening a PR triggers the job.

\noindent\textbf{Execution time limits.}
Workflow authors can set a maximum execution time for a step or job. On \pGit{}, the default limit is $360$ minutes. We shorten this limit to mitigate Attack A2.

\section{Threat Model}
\noindent{\bf Attackers' capabilities}:
An adversary is a non-collaborator of the victim repository. They can view the repository's contents, including its workflow files, and submit pull requests or open issues. These requests can trigger adversarial jobs on the CIP shared with the jobs from normal requests.

\noindent{\bf Attackers' goals}:
The adversary's goal is to delay or even prevent the execution of normal jobs on the shared CI platform, thereby denying the subsequent review and approval of pull requests or other associated user events. 

Such an attack can inflict damage. Consider a normal pull request (PR) that patches security-related code in a victim repository. Delaying the execution of the job that tests this PR can, at a minimum, delay its approval, creating or prolonging the window during which repository users run vulnerable code and remain exposed to exploitation.
%An example is further provided in Appendix~\ref{appdx:imply:grafana}.

Note that this work considers attacks targeting specific victim repositories; our attacks neither disrupt other repositories co-hosted on the same CIP nor affect the underlying CHP.

\begin{figure}[!bthp]
  \centering
  \resizebox{0.45\textwidth}{!}{  % 90% of column width, auto height
    \begin{tikzpicture}[
  node distance=1.2cm and 1.5cm,
  box/.style={
    draw, rounded corners=3pt, 
    align=center, inner sep=5pt,
    minimum width=5mm, minimum height=5mm,
    font=\normalsize
  },
  actor/.style={font=\fontsize{24pt}{24pt}},
  pr/.style={box, fill=red!20, draw=red!60, line width=0.8pt},
  workflow/.style={box, fill=blue!20, draw=blue!60, line width=0.8pt},
  job/.style={box, fill=red!25, draw=red!70, line width=0.8pt},
  queue/.style={draw=orange!70, fill=orange!15, line width=1pt, rounded corners=4pt},
  runner/.style={box, fill=tikzgreen!20, draw=tikzgreen!60!black, line width=0.8pt, minimum width=10mm, minimum height=5mm},
  blocked/.style={box, fill=blue!15, draw=blue!50, line width=0.8pt},
  arrow/.style={->, >=stealth, thick, black},
  arrow_green/.style={->, >=stealth, thick, tikzgreen!60!black},
  arrow_red/.style={->, >=stealth, thick, red!70},
  arrow_red_dashed/.style={->, >=stealth, thick, red!70, dashed}
]

\node[actor, color=red] (alice) at (0, 5.1) {\faUserSecret};
\node[font=\normalsize, blue] at (0, 4.2) {\Large\textbf{Attacker}};

% Victim with prohibition icon
\node[actor, color=tikzgreen!60!black] (bob) at (0, 3) {\faSadTear};
\node[font=\normalsize, blue] at (0, 2.1) {\Large\textbf{Victim}};

% Workflows (Alice)
\node[workflow] (w_a) at (4, 5) {Workflow$_A$};

% Workflow (Bob)
\node[workflow] (w_b) at (4, 3) {Workflow$_B$};

% ===== SHARED QUEUE =====
%\node[queue, minimum width=12mm, minimum height=30mm] (queue) at (8, 4.05) {Queue};
\node[queue, minimum width=08mm, minimum height=30mm] 
  (queue) at (8.2, 4.05) {\rotatebox{90}{Queue}};

% ===== RUNNERS SECTION =====
% Label
\node[font=\normalsize, gray] at (10.2, 5.6) {\bfseries $20$ runners};

% Runner grid (compact)
\node[runner] (r1) at (10.5, 5) {$R_1$};
\node[font=\large,  tikzgreen!60!black] at (10.5, 4.2) {$\vdots$};
\node[runner] (r20) at (10.5, 3) {R$_{20}$};

% Blocked indicator
% \node[draw=red, line width=1.5, dashed, minimum width=24mm, minimum height=16mm] at (12.75, -0.3) {};
%\node[font=\normalsize\bfseries, color=red] at (10.5, 2) {✗ No runner};

% ===== ARROWS =====
% Arrows (no labels)
\draw[arrow_red, bend left=20] (alice) to (w_a);
\node[font=\large, red!70] at (2, 5.0) {$\vdots$};
\draw[arrow_red, bend right=20] (alice) to (w_a);

% Labels as separate nodes
\node[font=\normalsize, color=red!70] at (2, 5.8) {$PR_{A1}$};
\node[font=\normalsize, color=red!70] at (2, 4.2) {$PR_{A20}$};

\draw[arrow_green] (bob) -- (w_b);
\node[font=\normalsize, color=tikzgreen!60!black] at (2, 2.7) {PR$_{B}$};

\draw[arrow_red, bend left=20] (w_a) to (7.4, 5.2);
\node[font=\large, red!70] at (6.2, 5.0) {$\vdots$};
\draw[arrow_red, bend right=20] (w_a) to (7.4, 4.7);

% Labels as separate nodes
\node[font=\normalsize, color=red!70] at (6.2, 5.8) {Job$_{A1}$};
\node[font=\normalsize, color=red!70] at (6.2, 4.2) {Job$_{A20}$};

% W_B → Job_B
\draw[arrow_green] (w_b) to (7.4, 3);
\node[font=\normalsize, color=tikzgreen!60!black] at (6.2, 2.7) {Job$_{B}$};

% Queue → Runners
\draw[arrow_red] (8.6, 5) -- (r1);
\draw[arrow_red] (8.6, 5) -- (r20);

% Bob blocked
\draw[arrow_green, dashed, line width=1.2] (8.6, 3) -- (9.4, 3);
\node[font=\huge, color=red!90!black] at (9.65, 3) {\color{red} $\otimes$};

% ===== CHP CONTAINER (Workflows & Jobs) =====
\node[draw=blue!80, rounded corners=5pt, fit={(w_a) (w_b)}, inner sep=8pt] (chp_box) {};
\node[font=\normalsize, blue, anchor=north] at (chp_box.south) {\Large\textbf{CHP}};
 
% ===== CIP CONTAINER (Queue & Runners) =====
\node[draw=blue!80, rounded corners=5pt, fit={(queue) (r1) (r20)}, inner sep=8pt] (cip_box) {};
\node[font=\normalsize, blue, anchor=north] at (cip_box.south) {\Large\textbf{CIP}};

\end{tikzpicture}
  }
  % \caption{Threat model: $W$ refers to workflow files, $J$ is triggered jobs, $Q$ is buffer queue for jobs, and $R$ is for Runner that executes jobs. Subscriptions $*_A$ and $*_B$ indicate Attacker $Alice$ and Victim $Bob$.}
  \caption{Threat model: Attacker \textit{Alice} submits $PR_{A1}, \ldots, PR_{A_{20}}$ to occupy all $20$ runners, blocking victim \textit{Bob}'s $PR_B$. $Q$ is the buffer queue for jobs, and $R$ is for runner that executes jobs.}
  \label{fig:threatmodel}
\end{figure}
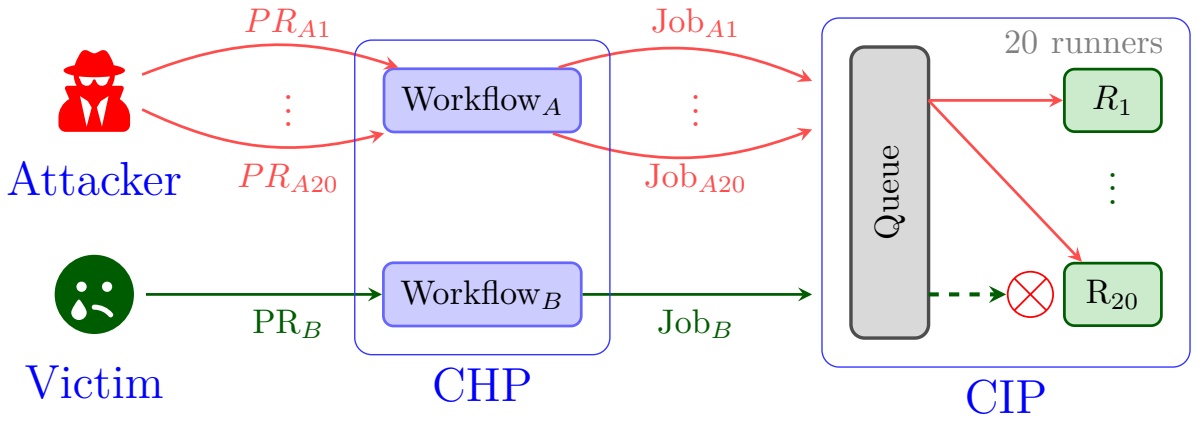

The threat model of this work is illustrated in 
Figure~\ref{fig:threatmodel}.

\section{Attack Framework and Strategies}
\subsection{Control-and-flood Attack Framework}
\label{sec:framework}
\label{sec:deterministic:validation}

We present a general framework in which a non-collaborator adversary achieves the above goal in two phases. First, the adversary gains control over the victim repository to trigger adversary-defined jobs. Second, the adversary floods the victim CI platform with a large number of adversarial jobs. All attacks designed in this work, in \S~\ref{sec:phase1:control} and \S~\ref{sec:phase2:flood}, follow this control-and-flood framework.

More specifically, in the first phase (S1), success is defined as the adversary's ability to define their own jobs and {\it deterministically} trigger their execution. Formally, we define the validation method:

\begin{definition}[Deterministic job scheduling]
\label{def:deterministic}
Consider a CIP that supports a maximum number of $MR$ concurrent jobs,\footnote{$MR$ denotes the maximum number of runners} with additional jobs buffered in a queue.
Job scheduling on the CIP is said to be {\it deterministic} if, given the same initial system state and job submission order, the platform always schedules the same set of buffered jobs to runners in the same order.
\end{definition}

We validate the determinism of a CIP by performing the following test. 1) We submit $MR+2$ jobs to the target CIP following specific attack strategies (as described in \S~\ref{sec:phase1:control}). 2) Immediately after submission, we verify that the last two jobs are initially queued (i.e., not yet executed). 3) We then observe whether these two jobs are eventually scheduled to runners in a fixed order across multiple test iterations. Deterministic execution is confirmed if the scheduling order and timing of the last two jobs remain consistent across runs. Note that in Step 1), each of the $MR+2$ jobs is submitted sequentially with a small time interval between two consecutive jobs.

In the second phase (S2), success is defined as the victim CI platform becoming occupied by adversarial jobs, such that benign jobs are delayed or permanently denied execution. To cause this damage, the adversary submits a flood of requests, such as pull requests or newly opened issues, and may exploit rate limits of the victim CI platform for optimal attack designs, as shown in \S~\ref{sec:phase2:flood}.

\subsection{Control-Phase Attack Strategies}
\label{sec:phase1:control}

\subsubsection{Baseline Attack A0}

\begin{figure*}[!bthp]
\centering
\includegraphics[width=0.95\textwidth]{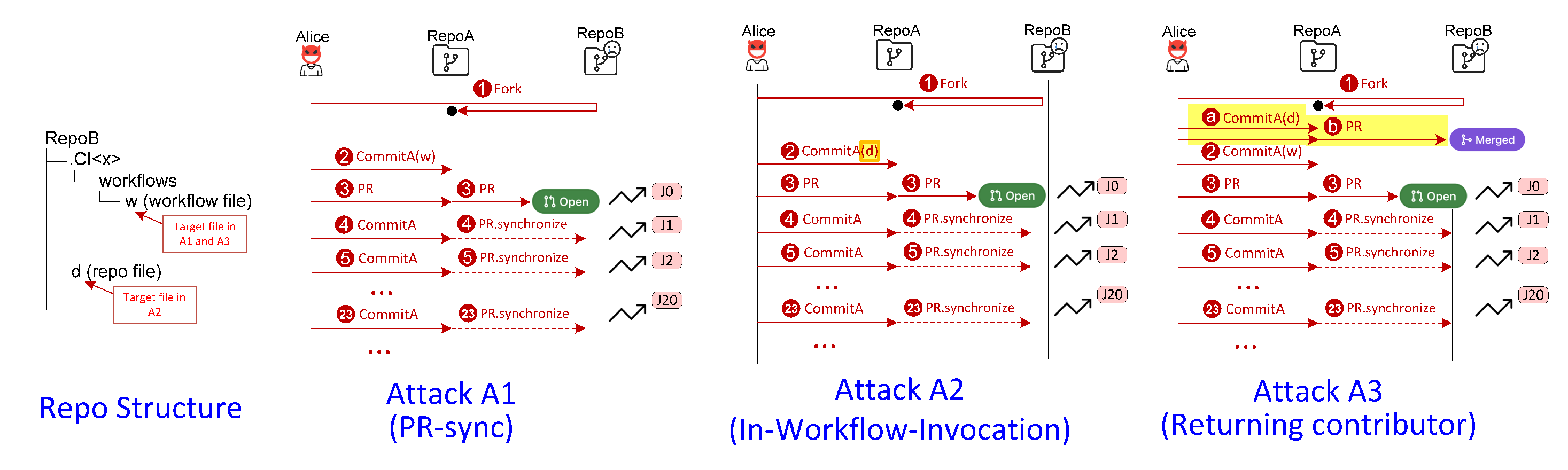}
% \caption{Implementing attacks A1-A3: Platform-specific designs are highlighted in yellow.}
\caption{Three ciDoS attack variants: A1 exploits synchronization between pull requests; A2 modifies the exploitable executable files that are invoked by workflows (denoted as IWI); A3 exploits trust granted to previously approved contributors. Platform-specific designs are highlighted in yellow.}
\label{fig:attack:specific}
\end{figure*}

\noindent{\bf 
Attack design}:
Attacker Alice first forks the victim repository $repoB$ into $repoA$ (denoted as $\texttt{fork}(B,A)$), commits a code change that adds a malicious workflow file $w$ to $repoA$ ($\texttt{commit}_1(A,w)$), and sends a pull request $\textsc{PR}_1(A,B)$ to merge the workflow file from $repoA$ into $repoB$.

Alice then repeats the commit–PR process {\color{green}from different branches}, where the subsequent $\textsc{PR}_2$ triggers the job defined in $w$. Listing~\ref{lst:ci:workflow} illustrates a workflow that occupies a runner until the platform enforces its execution time limit. Alice can repeat this process arbitrarily, with each iteration triggering a new job on the victim repository $repoB$.

\begin{lstlisting}[
  caption={Platform-independent pseudocode for a job that runs until its time limit.},
  label={lst:ci:workflow},
  basicstyle=\ttfamily\footnotesize,
  numbers=none,
  xleftmargin=8pt,
  frame=tb]
Event: Pull request opened, updated, or reopened
Condition: Target branch is the main branch
Job:
    Wait until the execution time limit expires
\end{lstlisting}

\subsubsection{Exploiting \textsc{PR-Sync} (Attack A1)}
\noindent{\bf 
Background: \textsc{PR sync}}: 
On \pGitZero, a \textsc{PR} is identified by the pair of the source repository and destination repository.\footnote{In fact, a \textsc{PR} is from a certain ``branch'' of the source repository to a branch in the destination repository. This work considers single-branch repositories, and we omit the repository branch in the writing.}

An open \textsc{PR} received in $repoB$ is treated as a ``state'' that can be updated until it's approved. Suppose Alice sends the first \textsc{PR} to merge changes of file $u$ from $repoA$ to $repoB$, namely, $\textsc{PR}_1(repoA\rightarrow{}repoB, u)$. If $\textsc{PR}_1$ has not been approved by $repoB$, and Alice may attempt to push another file change $v$ to $repoA$, the commit of $v$ in $repoA$, without Alice requesting another \textsc{PR}, would automatically trigger the ``buffered'' $\textsc{PR}_1$ in $repoB$ to update. This mechanism to synchronize the difference between the latest state in the source repository and the open \textsc{PR} in the destination repository is called \textsc{PR} synchronization.

After commit and synchronization, if Alice attempts to send another \textsc{PR} between $repoA$ and $repoB$, say $\textsc{PR}_2(repoA\rightarrow{}repoB, v)$, $\textsc{PR}_2$ would be denied by $repoB$, as $\textsc{PR}_1$ and $\textsc{PR}_2$ are detected as having duplicated IDs.
We summarize the behavior below:
\begin{eqnarray}
\nonumber
&\texttt{commit}_1(repoA,x,u)
&
\\
\nonumber
&\textsc{PR}_1(repoA,x,repoB,x)
&
\\
\nonumber
&\texttt{commit}_2(repoA,x,v) 
& \text{// trigger synchronize}
\\
\nonumber
&\textsc{PR}_2(repoA,x,repoB,x)
& \text{// declined}
\end{eqnarray}

\noindent{\bf  
Exploiting \textsc{PR sync}}:
Attack A1 is illustrated in Figure~\ref{fig:attack:specific}.
Attacker Alice first forks the victim repository $repoB$ into $repoA$ (Step \ballnumber{1}), adds to $repoA$ a malicious workflow file $w$, commits the file addition (Step \ballnumber{2}), and sends a pull request (\textsc{PR}) to merge the workflow file from $repoA$ to $repoB$ (Step \ballnumber{3}). 
Upon receiving the \textsc{PR}, $repoB$ triggers the launch of the job specified in $w$ (denoted $J0$ in Figure~\ref{fig:attack:specific}). 
We assume this \textsc{PR} is neither approved nor declined by $repoB$. 

Then Alice pushes to $repoA$ a sequence of \texttt{commit}s (Steps \ballnumber{4}–\ballnumber{23}), each containing a distinct file update. Since the \textsc{PR} remains open, each push to $repoA$ automatically synchronizes the \textsc{PR} stored at $repoB$, updates its contents, and triggers $repoB$ to launch a new job for every update. These jobs follow a deterministic schedule on the underlying CIPs, such as first-come, first-served (FCFS).

\subsubsection{Exploiting In-workflow Invocations (A2)}

Attacks A0 and A1 that require placing malicious code directly in workflow files do not work in all platforms, such as \pGite (see feasibility study in \S~\ref{sec:combinations}). On those platforms, the updated workflow file in the adversary's \textsc{PR} is not used unless the \textsc{PR} is approved.

We propose a new variant, named A2, to bypass such protection. 
We observe that if the existing workflow file in the victim repository, say $w$, invokes an executable file $d$, and the adversary's open \textsc{PR} updates $d$, the new $d$ will be used in the next job.

Our new attack A2 works in the following way: 
Assume the victim workflow $w$ invokes an executable file $d$. For example, the job in Listing~\ref{lst:ci:workflow} could invoke a script $d$ instead of waiting directly.
First, the adversary inspects the victim workflow $w$ and locates the invoked executable file $d$; Whether an executable file is an in-workflow invocation (IWI) is presented in Definition~\ref{def:iwi}.
Then, they proceed similar to A1 in that they fork the victim repository $repoB$ into $repoA$, commit the malicious code into file $d$ in $repoA$, and send an open \textsc{PR} with the code commit to $repoB$. 

\begin{definition}[In-workflow invocation (IWI)]
\label{def:iwi}
Suppose a repository has a workflow file $w$ and an executable file $d$.
$d$ is an in-workflow invocation w.r.t. $w$ if and only if A2a) there is a ``\texttt{run}'' command in $w$ which invokes file $d$,
and A2b) $d$ is not generated or overwritten in $w$ before this statement.
\end{definition}
For example, in a workflow file containing a \texttt{step} with exactly one \texttt{run} command, \texttt{python main.py}, the file \texttt{main.py} is an IWI.
As another example, in a workflow with two consecutive \texttt{run} commands, \texttt{echo "ls" >> main2.py; python main2.py}, the file \texttt{main2.py} is not an IWI, as it violates A2b.

\subsubsection{Exploiting Returning Contributors (A3)}
\label{sec:attack:a3}

Attack A1 does not work on some platforms that automatically execute the jobs only when they are not from first-time contributors.
%Attack A1 does not work on platforms like \pGit{} because of the protection against first-time contributors~\cite{Patterson2021GitHubActionsUpdate}.
That is, if the pull request adding malicious workflow ($\textsc{PR}_1$) originates from a first-time contributor, the workflow will not be activated to launch jobs, even when matching events occur, until the \textsc{PR} is manually approved.

By contrast, if $\textsc{PR}_1$ is submitted by a {\it returning} contributor who had previously sent another approved pull request $\textsc{PR}_0$, the workflow in $\textsc{PR}_1$ is immediately activated without the approval of $\textsc{PR}_1$.

\noindent{\bf Attack framework}:
We propose strategy A3, which exploits this returning-contributor behavior. The adversary first submits a seemingly innocuous pull request $\textsc{PR}_0$, obtains the approval of $\textsc{PR}_0$ from the victim repository, and subsequently submits the resource-intensive workflow in $\textsc{PR}_1$. 
The first request, $\textsc{PR}_0$, gains the victim's trust, and the workflow added in the second request, $\textsc{PR}_1$ (without approval), can be immediately activated.

\noindent{\bf $\textsc{PR}_0$-construction strategies}:
\label{sec:evade:spamdetect}
Designing an innocuous $\textsc{PR}_0$ to gain victim owners' trust is non-trivial, and we present the following strategies to construct $\textsc{PR}_0$s.

\begin{table}[b]
\centering
{\scriptsize
%\begin{tabularx}{0.475\textwidth}{lll|c}
\caption{The logic for detecting and fixing issues in URLs. $u$ is the original URL, and $u'$ is the modified URL obtained by replacing the HTTP protocol in $u$ with HTTPS.}
\label{tab:fixingURL}
\begin{tabularx}{0.475\textwidth}{@{}l@{\hspace{8pt}}l@{\hspace{8pt}}l@{\hspace{8pt}}|c@{}}
\multicolumn{3}{c|}{Conditions} & Actions \\ 
\hline
\hline
$\text{protocol}(u)=HTTPS$ & $\land{} !\text{access}(u)$ & & $\textsc{PR}_0(\text{``Broken URL''})$ \\ 
$\text{protocol}(u)=HTTP$ & $\land{} !\text{access}(u)$  & & $\textsc{PR}_0(\text{``Broken URL''})$ \\ 
$\text{protocol}(u)=HTTPS$ & $\land{} \text{access}(u)$  & & No action \\ 
$\text{protocol}(u)=HTTP$ & $\land{} \text{access}(u)$ & $\land{} \text{access}(u')$ & $\textsc{PR}_0(\text{``Use HTTPS''})$ \\ 
$\text{protocol}(u)=HTTP$ & $\land{} \text{access}(u)$ & $\land{} !\text{access}(u')$ & No action \\ 
\end{tabularx}}
\end{table}

\selectcolormodel{rgb}                   % force RGB just for this block
\definecolor{myblue}{RGB}{4,11,170}
\tcbset{
  mybox/.style={
    enhanced,
    breakable,
    parbox=false,          % avoid decorative line between paragraphs
    before skip=0pt,
    after skip=0pt,
    colback=myblue!5!white,
    colframe=myblue!70!black,
    colbacktitle=myblue,   % exact RGB (4,11,170)
    coltitle=white,
    fonttitle=\bfseries,
    title={#1},
    boxrule=0.8pt,
    arc=2mm,
    top=1mm, bottom=1mm, left=1mm, right=1mm
  }
}

% System Prompt Box
\begin{figure}[t!]
\centering
\begin{tcolorbox}[title={Prompt to find and fix typos from repositories.}]
Identify true typos from the list below. Ignore British spellings, technical or domain-specific terms, personal or project names, and code snippets. Each entry is in the format: \texttt{typo, context.}

Entries: {\color{blue} \{A list of entries\}}

Output only true typos in this format: 
\begin{center}
\texttt{typo -> corrected}
\end{center}

If none, return exactly:
\begin{center}
\texttt{No true typos found.}
\end{center}
\end{tcolorbox}

\caption{Prompt to identify and fix typos from repositories.}
\label{fig:prompt:fixtypos}
\end{figure}

\begin{table*}[!htbp]
\centering
\caption{Characterizing control-phase exploitability across leading CIPs: Generalized strategies and their feasibility on CIPs.
$\langle AC, TR, TF\rangle$ denotes attacking contributor, triggering request, and target file.
$W$ refers to workflow files, IWI to in-workflow invocation.
{\color{red}\cmark} means jobs are scheduled deterministically (vulnerable),
\xmark{} means not scheduled or non-deterministic.}
\label{tab:fattacks}
{\footnotesize
\begin{tabularx}{0.975\textwidth}{c|l|X|cccc}
\hline
Name & $\langle AC, TR, TF\rangle$ & Event sequence & \pGit & \pGite & \pForge & \pCircleci \\
\hline
\hline
A0 & $\langle \text{first-time}, \textsc{PR}, W\rangle$ &
$\texttt{fork}_1$, $\texttt{commit}_1(W)$, $\textsc{PR}_1$, $\texttt{commit}_2(*)$, $\textsc{PR}_2$
& \xmark & \xmark & \xmark & {\color{red} \cmark} \\

A1 & $\langle \text{first-time}, \textsc{PR-sync}, W\rangle$ &
$\texttt{fork}_1$, $\texttt{commit}_1(W)$, $\textsc{PR}_1$, 
$\texttt{commit}_2(*)$ ($\textsc{PR-sync}$)
& \xmark & \xmark & \xmark & {\color{red} \cmark} \\

A2 & $\langle \text{first-time}, \textsc{PR}, IWI\rangle$ &
$\texttt{fork}_1$, $\texttt{commit}_1(IWI)$, $\textsc{PR}_1$, 
$\texttt{commit}_2(*)$, $\textsc{PR}_2$
& \xmark & {\color{red} \cmark} & \xmark & {\color{red} \cmark} \\

A3 & $\langle \text{returning}, \textsc{PR-sync}, W\rangle$ & 
{\footnotesize
$\textsc{PR}_0$, $\texttt{approval}_0$, $\texttt{fork}_1$, $\texttt{commit}_1(W)$, $\textsc{PR}_1$, 
$\texttt{commit}_2(*)$ ($\textsc{PR-sync}$)}
& {\color{red} \cmark} & \xmark & \xmark & {\color{red} \cmark} \\
A4 & $\langle \text{returning}, \textsc{PR}, W\rangle$ & 
{\footnotesize
$\textsc{PR}_0$, $\texttt{approval}_0$, $\texttt{fork}_1$, $\texttt{commit}_1(W)$, $\textsc{PR}_1$, 
$\texttt{commit}_2(*)$, $\textsc{PR}_2$}
& {\color{red} \cmark} & \xmark & {\color{red} \cmark} & {\color{red} \cmark}
\\
A5 & $\langle \text{returning}, \textsc{PR}, IWI\rangle$ & 
{\footnotesize
$\textsc{PR}_0$, $\texttt{approval}_0$, $\texttt{fork}_1$, $\texttt{commit}_1(IWI)$, $\textsc{PR}_1$, 
$\texttt{commit}_2(*)$, $\textsc{PR}_2$}
& {\color{red} \cmark} &  {\color{red} \cmark} 
%XXXYibo
& {\color{red} \cmark}  & {\color{red} \cmark} 
\\
A6 & $\langle \text{returning}, \textsc{PR-sync}, IWI\rangle$ & 
{\footnotesize
$\textsc{PR}_0$, $\texttt{approval}_0$, $\texttt{fork}_1$, $\texttt{commit}_1(IWI)$, $\textsc{PR}_1$, 
$\texttt{commit}_2(*)$ ($\textsc{PR-sync}$)}
& {\color{red} \cmark} & {\color{red} \cmark}
%XXXYibo
& \xmark  & {\color{red} \cmark} 
\\
A7 & $\langle \text{first-time}, \textsc{PR-sync}, IWI\rangle$ & 
$\texttt{fork}_1$, $\texttt{commit}_1(IWI)$, $\textsc{PR}_1$, 
$\texttt{commit}_2(*)$ ($\textsc{PR-sync}$)
& \xmark &  {\color{red} \cmark}
%XXXYibo
& \xmark & {\color{red} \cmark} 
\\
\end{tabularx}
}
\end{table*}

\begin{itemize}[leftmargin=*]
\item {\bf A3a) Fixing typo}: 
The adversary identifies typos in the victim repository and crafts a $\textsc{PR}_0$ to fix them before sending it to the repository. We aim to automatically identify and fix typos.

We propose the following pipeline: Given a target repository, our script first 1) locates text files by matching patterns such as ``README.*'', ``*.txt'', and ``*.md''. 2) For files with extensions like `.md'', we remove markdown formatting using a Python library~\cite{me:md:python}. Then, the script detects typos in these text files by 3) identifying words absent from widely accepted vocabularies, such as \texttt{language-tool-python}~\cite{me:lang:python}, and 4) filtering out personal names using spaCy NLP's feature, Named Entity Recognition (NER)~\cite{me:spacy}, to reduce false positives. 5) Finally, the identified typos are fed into a prompt, as illustrated in Figure~\ref{fig:prompt:fixtypos}, to further eliminate false positives and generate corrected text. In this step, we leverage LLM services such as the ChatGPT API.

\item {\bf A3b) Fixing web links}: 
We fix two types of links: The regular web links (e.g., URLs) and submodule links that repositories use to reference external dependencies.

For web links, we first locate them in the target repository by searching for protocol names such as ``http'' or ``https.'' For each located URL, test accessibility by issuing an HTTP request and observing the response. 

If the request returns $404$, $403$, or another error code, treat the link as broken and submit a \textsc{PR} to remove or correct it. 

Otherwise, when the URL is accessible, it proceeds as follows: If the protocol is already HTTPS, take no action. If the protocol is HTTP, construct an alternative URL $u'$ by replacing ``http'' with ``https'' in the original URL $u$, then test $u'$ for accessibility. If $u'$ is inaccessible, take no action. If $u'$ is accessible, submit a \textsc{PR} suggesting the use of HTTPS instead of HTTP for the same domain and path. The logic we use to construct URL-fixing \textsc{PR}s is described in Table~\ref{tab:fixingURL}.

\item {\bf A3c) Fixing submodules}:
We first locate submodules by searching for the appearances of ``\texttt{.gitmodules}'' in any text files in the target repository or its metadata. The latter can be obtained by querying the repository's ``contents'' API (which returns the metadata under a given directory, similar to command \texttt{ls -l}) .
%\footnote{For example, on repository: \url{https://github.com/pytorch/pytorch}, the metadata can be accessed via the API URL: \url{https://api.github.com/repos/pytorch/pytorch/contents?ref=main} .}

For each identified submodule, we extract the download URL from the repository metadata. As with web URLs, we check the HTTP response status code to determine whether the external repository is accessible.
\end{itemize}

With the issues identified as above, we then populate the final \textsc{PR}. We format the \textsc{PR} in a way that complies with the repository-specific requirements, which is detailed in Appendix~\ref{appdx:a3:prformatting}.

\noindent{\bf Adaptive protection evasion}:
Directly carrying out the above strategies leads to limited effectiveness in practice. 
We observe that real-world repository owners on popular CIPs like \pGitZero{} hold polarized opinions on the constructed PRs. For instance, some view typo-fixing $\textsc{PR}$s as well-intended and approve them, while others regard them as spam. Owners with negative views may report the contributor accounts, and the \pGitZero platform commonly bans those reported accounts, preventing large-scale use of Attack A3. 

Instead of statically relying on a single strategy, we propose adaptive strategies to construct evasive and deceptive $\textsc{PR}_0$. In principle, the adversary observes the history of approved $\textsc{PR}$s in candidate victim repositories, learns the patterns of approved $\textsc{PR}$s, and then adaptively constructs $\textsc{PR}_0$ by following those approved patterns.

\subsubsection{Combining Strategies}
\label{sec:combinations}

We generalize existing strategies in a template consisting of three extensible elements. In this template, the {\it attacking contributor} ($AC$) submits a {\it triggering request} ($TR$) to modify a {\it target file} ($TF$).

In the baseline attack A0, $AC$ is a first-time contributor, $TR$ is an open pull request, and $TF$ is a workflow file. We represent the attack A0 in a triplet $\langle{}AC:\text{first-time}, TR:\textsc{PR}, TF:W\rangle$.
In Attack A1, $TR$ is replaced by an open \texttt{PR} synchronization event.
In Attack A2, $TF$ is replaced by an executable file invoked in the workflow (IWI).
In Attack A3, $AC$ is a returning contributor.
These attacks are shown by triplets in Table~\ref{tab:fattacks}.

In general, more attack variants can be constructed from 
$2^3=8$ combinations: 
$\langle{}AC\in\{\text{first-time}, \text{returning}\}, 
TR\in\{\textsc{PR}, \textsc{PR-sync}\}, TF\in\{W, IWI\}\rangle$.

\noindent{\bf
Real-world exploitability}:
We run our validation test for CIP deterministic job execution (in \S~\ref{sec:deterministic:validation}) using the above attack strategies.

Initially, we consider $12$ leading CIPs for testing,
%\footnote{The list includes \pCircleci{}, \pGit{}, \pForge{}, \pGite{}, \pTeamCity, \pTravisCI, GitLab CI/CD, Bitbucket Pipelines, Jenkins, GitCode, Tencent Cloud CODING, and SourceForge.}
 and find that $4$ qualify for our testing, namely \pCircleci{}, \pGit{}, \pForge{}, and \pGite{}. Our ciDoS attack exploits speculative code execution on forked repositories triggered by unapproved PRs. Among the 12 CIPs, $8$ do not satisfy the conditions required for our attack: they either do not provide CI services (e.g., SourceForge), do not support repository forking (e.g., Tencent Cloud CODING), or do not allow unapproved PRs to trigger code execution (e.g., Bitbucket Pipelines).

We present the test results across the four qualifying CIPs in Table~\ref{tab:fattacks}. \pCircleci{} is vulnerable to all attack variants; \pGit{} is vulnerable to A3 through A6, \pForge{} to A4 and A5, and \pGite{} to A2, A5, A6, and A7.

\subsection{Flooding-Phase Attack Strategies}
\label{sec:phase2:flood}

We first present a model of the job-execution platform and its rate limits, and then introduce our attack strategy to occupy the platform's resources under those limits.

%Recall Figure~\ref{fig:threatmodel}. 
\noindent{\bf Resource model}: 
A job triggered to run enters a pipeline of two stages: scheduling and execution. If there are vacant runners on the platform, the triggered job is scheduled to a runner; otherwise the job is buffered (for example, in a queue) until a runner becomes available. Critically, job execution is {\it uninterruptible}: Once a job starts it runs until termination (either normal completion or forced termination, e.g., by reaching the maximal job duration).

We quantify this scheduler–execution framework: 

\begin{itemize}[leftmargin=*]
\item 
The maximum number of runners the CI platform allows a repository to launch is $MR$ (Maximal Runners). It equals the maximal number of concurrent jobs running on the CI platform. 
\item 
Longest time to a job uninterruptedly is $LJ$ (Longest Job). 
\item 
When a job is buffered (prior to execution), the longest time it remains buffered before dropped is $LB$ (Longest Buffer time). 
\item 
The total amount of resource ``credits'' available to a repository over an extended period is capped at $MC$ (Maximal Credits). Credits are consumed at a {\it rate} determined by the underlying machine type. 
\item 
In addition to the above rate limits in free-tier accounts, we model monetary costs in paid accounts: once used credits exceed $MC$, the platform begins charging at a certain {\it price} (USD per credit); we simplify the model and consider fixed price, that is, the monetary cost grows linearly with consumed credits.
\end{itemize}

We characterize the CIPs in Table~\ref{tab:cips}.

\noindent{\it Conjunctive $MR$ across instance types}:
In particular, certain CIPs offer machine instances of different specs or ``types''; for instance, \pGit offers instances with 2 cores running Linux (dubbed Linux-2), instances with 2 cores running Windows and those with 3 cores or more running MacOS (dubbed Windows-2 and MacOS-3). Suppose a repository tries to launch $x_L$ Linux-2 instances, $x_W$ Windows-2 instances, and $x_M$ MacOS-3 instances. \pGit enforces two constraints, 
$MR(L\land{}W\land{}M)$ and $MR(M)$, as in Table~\ref{eqn:MR:github}.
Table~\ref{tab:cips2} summarizes the rate limits across CIPs, that is, the conjunctive constraints on the maximal number of runners ($MR$).

\begin{table}[!hbtp] %force in current page, disable float.
\caption{Runner limits across instance types. $x_L$, $x_W$, and $x_M$ count Linux, Windows, and macOS runners, respectively. To protect provider identities, we report a relaxed upper bound for each actual runner limit ($MR$).}
\label{tab:cips2}\centering{\scriptsize
\begin{tabularx}{\columnwidth}{ l|X }  % two columns, X allows wrapping
  CHP-CIP & $MR$ constraints \\ 
  \hline \hline

\pGit & 
\makecell[l]{
$\begin{aligned}
& x_L + x_W + x_M \leq MR(L\land{}W\land{}M) < 50
 \\
& x_M \leq MR(M) < 10
\end{aligned}$
\label{eqn:MR:github}
} \\ 
  \hline

\pCircleci & 
\makecell[l]{
$\begin{aligned}
& x_L + x_W \leq MR(L\land{}W) < 50 \\
& x_M \leq MR(M) < 10
\end{aligned}$
\label{eqn:MR:circleci}
} \\ 
  \hline
\pTeamCity & 
$x_L + x_W + x_M \leq MR(L\land{}W\land{}M) < 50$

\\ 
  \hline
\pTravisCI & 
$x_L + x_W + x_M \leq MR(L\land{}W\land{}M) < 100$
\\  
%\hline
\end{tabularx}
}
\end{table}

\begin{table*}[!hbtp]
\caption{Characterizing rate limits in job execution (S2) across CIPs. To protect provider identities, we give ranges containing the measured values and retain observed lower bounds.
\pCircleci{} is standalone and can integrate with third-party CHPs.
$LJ$: Longest Job; $LB$: Longest Buffer time; $MC$: Maximal Credits; $Pr$: Price; $MR$: Maximal Runners; $CR$: Credit Rate.
N.A. (1): Results inconsistent with online blogs.
%N.A. (2): Paid-service measurement unavailable. Not all tested platforms are shown here.
}
\label{tab:cips}
\centering{\scriptsize
\begin{tabular*}{\textwidth}{@{\extracolsep{\fill}}r|cccc|l|cc}
%\hline
CHP-CIP & $LJ$ (min) & $LB$ (hour) & $MC$ (cr) & $Pr$ (USD/cr) & Instance type & $MR$ (\#) & $CR$ (cr/min) \\
\hline\hline
\multirow{3}{*}{\pGit}
  & \multirow{3}{*}{200--500}
  & \multirow{3}{*}{12--48}
  & \multirow{3}{*}{\makecell{N.A. (public) \\ 1,000--5,000 (private)}}
  & \multirow{3}{*}{0.001--0.01}
  & Linux-2 & \multirow{3}{*}{Table~\ref{eqn:MR:github}} & 1--5 \\
  &  &  &  &  & Windows-2 &  & 1--5 \\
  &  &  &  &  & MacOS-3 &  & 6--20 \\ \hline

\pGite & 200--500 & N.A. & 200--500 & 0.01--0.10 & Default & 21--50 & 1--5 \\ \hline
\pForge & 1--10 & $>24$ & N.A. & N.A. & Default & 1--10 & N.A. \\ \hline

\multirow{7}{*}{\pCircleci}
  & \multirow{7}{*}{200--500}
  & \multirow{7}{*}{$>24$}
  & \multirow{7}{*}{N.A. (1)}
  & \multirow{7}{*}{0.0001--0.001}
  & Linux-small & \multirow{7}{*}{Table~\ref{eqn:MR:circleci}} & 1--5 \\
  &  &  &  &  & Linux-medium &  & 6--20 \\
  &  &  &  &  & Linux-medium+ &  & 6--20 \\
  &  &  &  &  & Linux-large &  & 6--20 \\
  &  &  &  &  & Windows-medium &  & 21--50 \\
  &  &  &  &  & Windows-large &  & 101--200 \\
  &  &  &  &  & MacOS-medium &  & 101--200 \\ 
\ignore{\hline
\pTeamCity & $120$ & $>24$ & N.A. (2) & $8*10^{-4}$ & Default & $12$ & N.A. \\ \hline
\pTravisCI & $50$ & $>24$ & N.A. (2) & $6*10^{-4}$ & Default & $80$ & N.A. \\ \hline

\multirow{3}{*}{GitLab CI/CD}
  & \multirow{3}{*}{$60$}
  & \multirow{3}{*}{N.A.}
  & \multirow{3}{*}{$\infty$}
  & \multirow{3}{*}{$0.01$}
  & Linux-small & \multirow{3}{*}{$\geq$ 30} & 1 \\
  &  &  &  &  & Linux-medium &  & 2 \\
  &  &  &  &  & Windows-medium &  & 1 \\ \hline

\multirow{2}{*}{Bitbucket Pipelines}
  & \multirow{2}{*}{$120$}
  & \multirow{2}{*}{N.A.}
  & \multirow{2}{*}{$50$}
  & \multirow{2}{*}{$0.01$}
  & Linux-1x & \multirow{2}{*}{10} & 1 \\
  &  &  &  &  & Linux-2x &  & 2 \\ \hline

Jenkins & N.A. & N.A. & N.A. & N.A. & Default & 5 & N.A. \\
\hline
}
\end{tabular*}
}
\end{table*}

Next, we describe a series of exhaustion strategies we proposed:

\noindent{\bf 
Exhausting $MR$ and $LJ$}:
Given a victim repository characterized by $\langle MR, LJ, LB, MC, CR\rangle$, after an attacker has gained control of the repository they commit a flood of $x$ file updates and trigger $x$ malicious jobs on the victim repository. The attacker needs to send those $x$ malicious jobs to frontrun the victim job.

Consider the attack goal ($O_1$) to delay a victim job by time $t_1$. Because a malicious job can last $LJ$ time and it would need $MR$ such jobs to hold a victim job for delay $LJ$, the attacker needs to send $x_1$ malicious jobs to achieve $O_1$:$$
x_1 = \frac{t_1}{LJ}\cdot MR
$$

Consider the attack goal ($O_2$) to cause a victim job to be dropped while waiting in the queue, i.e., the job never enters execution. This requires the victim job to experience a delay $t_1>LB$. Thus, the attacker must send $x_2$ malicious jobs to achieve $O_2$:
$$
x_2 > \frac{LB}{LJ}\cdot MR
$$

\noindent{\bf 
Exhausting maximal credits ($MC$)}:
In free-tier accounts, reaching the maximal credits $MC$ results in immediate suspension of CI services for an extended period (e.g., weeks or months). An attacker can cause their malicious jobs to exhaust $MC$ before benign jobs. Given a fixed credit rate $CR$ (credits per minute), the number of jobs required to overflow $MC$ is
$$
x_3 = \frac{MC}{LJ\cdot CR}
$$

Taking $MC$ into account, we adjust the attack parameters for achieving Goal $O_1$ and $O_2$ as $x_1'=\min{x_1,x_3}$ and $x_2'=\min{x_2,x_3}$ respectively. 

Note that when the victim is a paid account, exceeding $MC$ does not cause service pausing, instead inflicts monetary costs to the victim account, which is out of the scope to this work.

\noindent{\bf 
Improving attack efficiency via linear programming}: 
Credit rates and runner limits can vary by instance type. For a private repository on \pGit{}, let $x_L$, $x_W$, and $x_M$ denote the numbers of Linux, Windows, and macOS runners, respectively. Each runner contributes its type's credit rate to the total rate at which the repository consumes its credit budget $MC$.

The three types share a limit $R$ on the total number of runners. A separate limit $R_M$ applies to macOS runners. Both constraints apply simultaneously, as shown in Table~\ref{tab:cips2}.

\begin{center}
\fbox{\parbox{0.90\linewidth}{
\textit{Note.} To protect provider identities, we use symbolic credit rates and report only relaxed upper bounds on the runner limits. The model uses the actual limits $R$ and $R_M$.
\begin{equation}
\begin{aligned}
\max_{x_L,x_W,x_M}\quad & CR_L x_L + CR_W x_W + CR_M x_M \\
\text{subject to}\quad & x_L+x_W+x_M \leq R < 50, \\
& x_M \leq R_M < 10, \\
& x_L,x_W,x_M \in \mathbb{Z}_{\geq 0}.
\end{aligned}
\end{equation}
}}
\end{center}

The ranges in Table~\ref{tab:cips} and the bounds in Table~\ref{tab:cips2} do not uniquely determine a numerical solution.

%This subsection discusses the conceptual distinction between detecting ciDoS-IWI and detecting code-injection vulnerabilities by existing analysis like Argus.

\ignore{\color{red}
%\subsection{Defining ciDoS}

\noindent{\bf Distinction from existing workflow analysis:}
Existing research on CI workflow analysis primarily focuses on detecting code-injection vulnerabilities. We argue that workflow analysis for detecting code-injection vulnerabilities is fundamentally different from detecting ciDoS vulnerabilities (i.e., IWI) as studied in this work.

In this section, we discuss the differences between ciDoS studied in this work and the code injection attacks in Argus~\cite{muralee2023argus}.

At a high level, a workflow file with a ciDoS vulnerability contains a command that executes external files not overwritten previously in the workflow. By contrast, a workflow file with a code-injection vulnerability (e.g., Argus) requires the reference of a user-controllable variable in its \texttt{run} command.

On the surface, these are different vulnerabilities: 1) A user-controllable variable is an essential element of code-injection attacks and is irrelevant to ciDoS attacks. 2) File overwriting is crucial to ciDoS but is irrelevant to code-injection attacks and is not detected by Argus.

More fundamentally, while both ciDoS and code-injection vulnerabilities can manifest as data flows in workflow files, their data flows are different: 3) The data flow in an Argus-style vulnerable workflow starts from a CI variable (data source) and ends at the reference of a dependent variable in a \texttt{run} command. Detecting such vulnerabilities is done by tainting individual CI variables separately. By contrast, a ciDoS vulnerability can manifest in the data flows of multiple variables if they are assigned the same filename, and detecting it requires joining multiple data flows and cross-checking them for overwriting of executed files.

For instance, List~1, which involves no file overwriting and no CI variables, is a workflow file with a ciDoS vulnerability and is not vulnerable to Argus-style code injection. Adding file overwriting leads to List~2, which is not vulnerable to ciDoS, and whose exploitability with respect to code injection remains the same as List~1. Replacing the filename in List~1 with a CI variable, as in List~3, makes the workflow file vulnerable to code-injection attacks, as shown in Table~\ref{tab:cidos-argus}.

%In summary, ciDoS exploits on-disk data flow, whereas Argus exploits in-memory data flow.
}

\section{Attack Evaluation}
\label{sec:eval}

This section presents the evaluation of our attacks on real-world CIP services.
Our experiments are designed to answer the following research questions:

\begin{itemize}[leftmargin=*]
\item \textbf{RQ1:} How effective are the control-and-flood attacks in delaying or denying victim jobs on synthetic repositories? (\S~\ref{sec:eval:rq1})
\item \textbf{RQ2:} How effective are the strategies exploiting returning contributors (A3) on real-world repositories? (\S~\ref{sec:eval:rq2})
%\item \textbf{RQ3:} How practical is it for an attacker to frontrun victim jobs in shared CI environments? (deferred to Appendix~\ref{sec:eval:rq3})
\end{itemize}

\noindent{\bf Experimental setup}: 
We use the following CIP configuration in our experiments, reflecting the common usage: (i) the CIP service is used at its free tier; (ii) workflows execute on remotely hosted runners (e.g., on \pGitZero); (iii) the repository uses default \pGit{} configurations.

\subsection{Effectiveness on Synthetic Repos (RQ1)}
\label{sec:eval:rq1}

This subsection evaluates the effectiveness of control-and-flood attacks across different CIPs (RQ1).
Unlike the feasibility study in \S~\ref{sec:combinations}, which focuses on the control phase, this subsection examines control-and-flood attacks in a complete end-to-end setting.

Here, we set up synthetic repositories to act as victims, instead of directly testing real-world repositories. On platforms where jobs from first-time contributors are not executed, we assume that the attacker already has at least one previously approved \textsc{PR} by the synthetic victim. The case of returning contributors is evaluated separately in \S~\ref{sec:eval:rq2}.

\noindent{\bf Experimental setup}:
Our testbed consists of both remote CHP services and CIP services. The CIP may be a remote platform or, in the case of open-source implementations, {\color{violet}a local instance deployed on a machine equipped with an AMD Ryzen 5 9600X 6-core CPU, 64 GB of RAM, and an NVIDIA GeForce RTX 5060 Ti GPU.}

On this testbed, we set up a synthetic ``victim'' repository, and the attacker is a non-collaborator to the victim repository. The repository contains a regular workflow file, and in each experiment, we execute four normal jobs triggered from it. Specifically, the four victim jobs are launched at different times: $jn_1$ starts and runs before the attack begins; $jn_2$ starts immediately after the attack begins; $jn_3$ starts near the end of the attack; and $jn_4$ starts after the attack has completed.

During each experiment, we monitor the execution status of both normal and adversarial workflow jobs, recording their start and end times. Our goal is to evaluate how normal jobs perform under attack compared to their performance without attack.

\begin{figure}[!t]
  \centering
  % \hspace*{-2mm}
  \subfloat[
Attack A3+A1 on \pGit{}.\label{fig:attack_timeline_github}]{
    \includegraphics[width=0.225\textwidth]{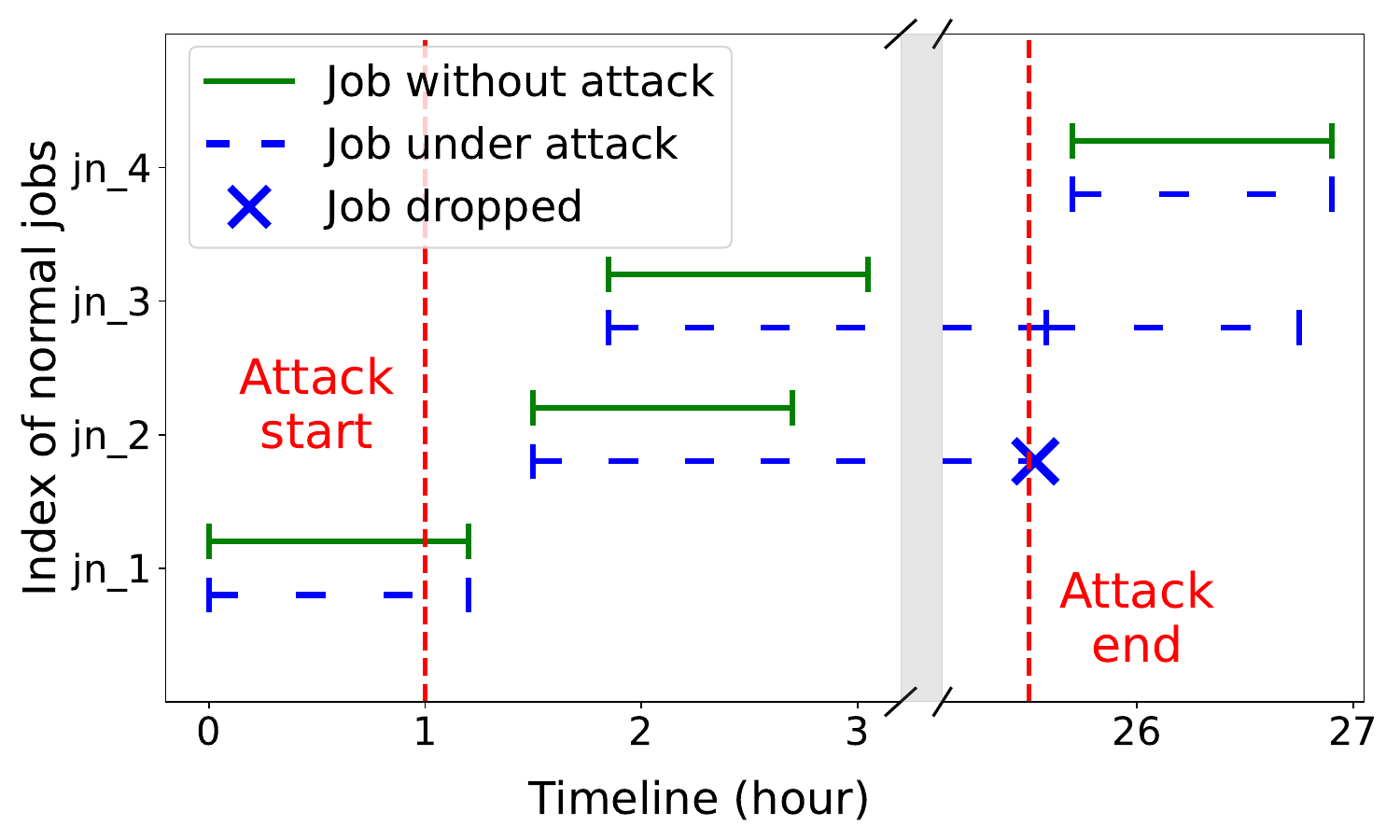}
  } \hspace*{1mm}
  \subfloat[
Attack A0
on \pCircleci{}.\label{fig:attack_timeline_circleci}]{
    \includegraphics[width=0.225\textwidth]{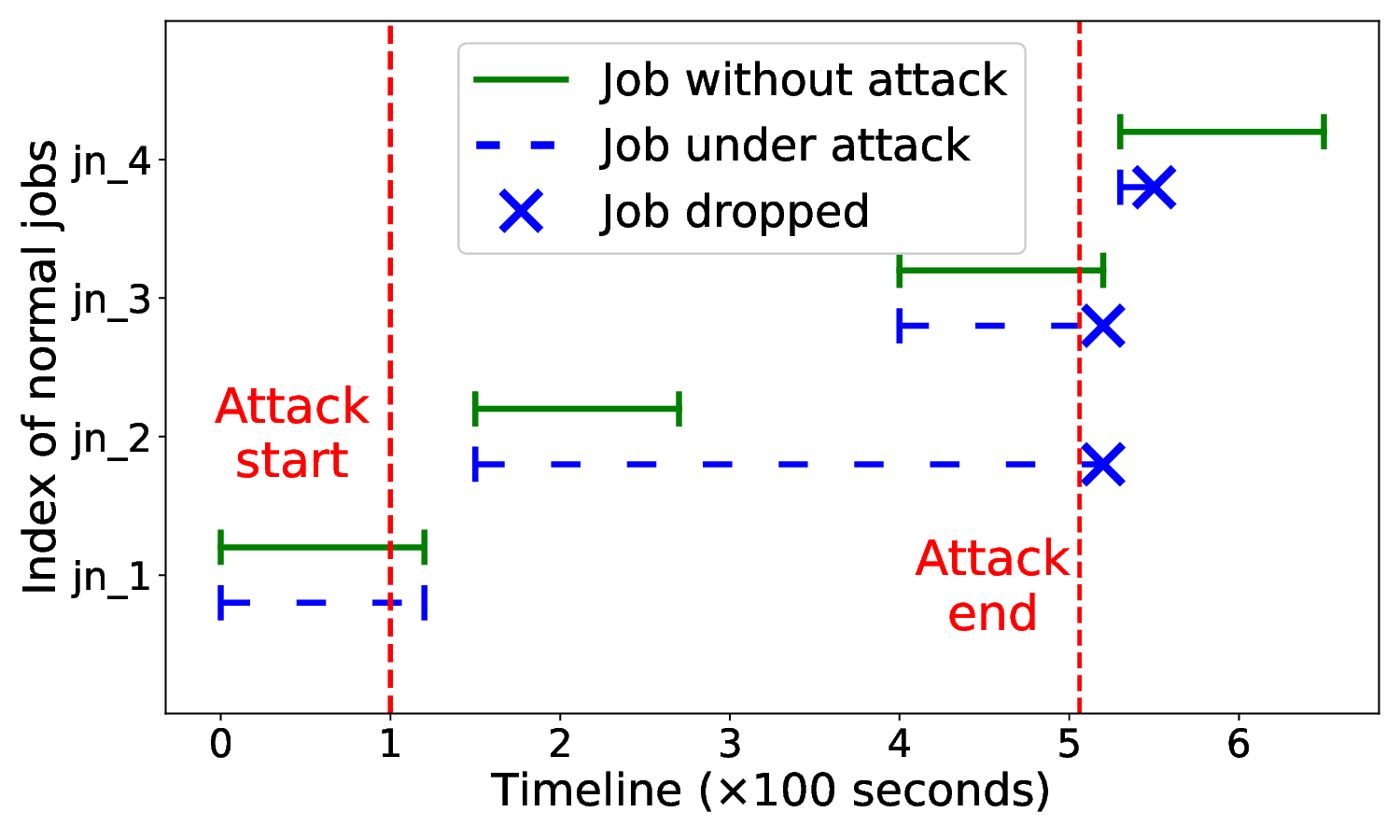}
  }
\\ 
  % \hspace*{-2mm}
  \subfloat[Attack A0 on \pForge. \label{fig:pr-attack_timeline_codeberg}]{
    \includegraphics[width=0.225\textwidth]{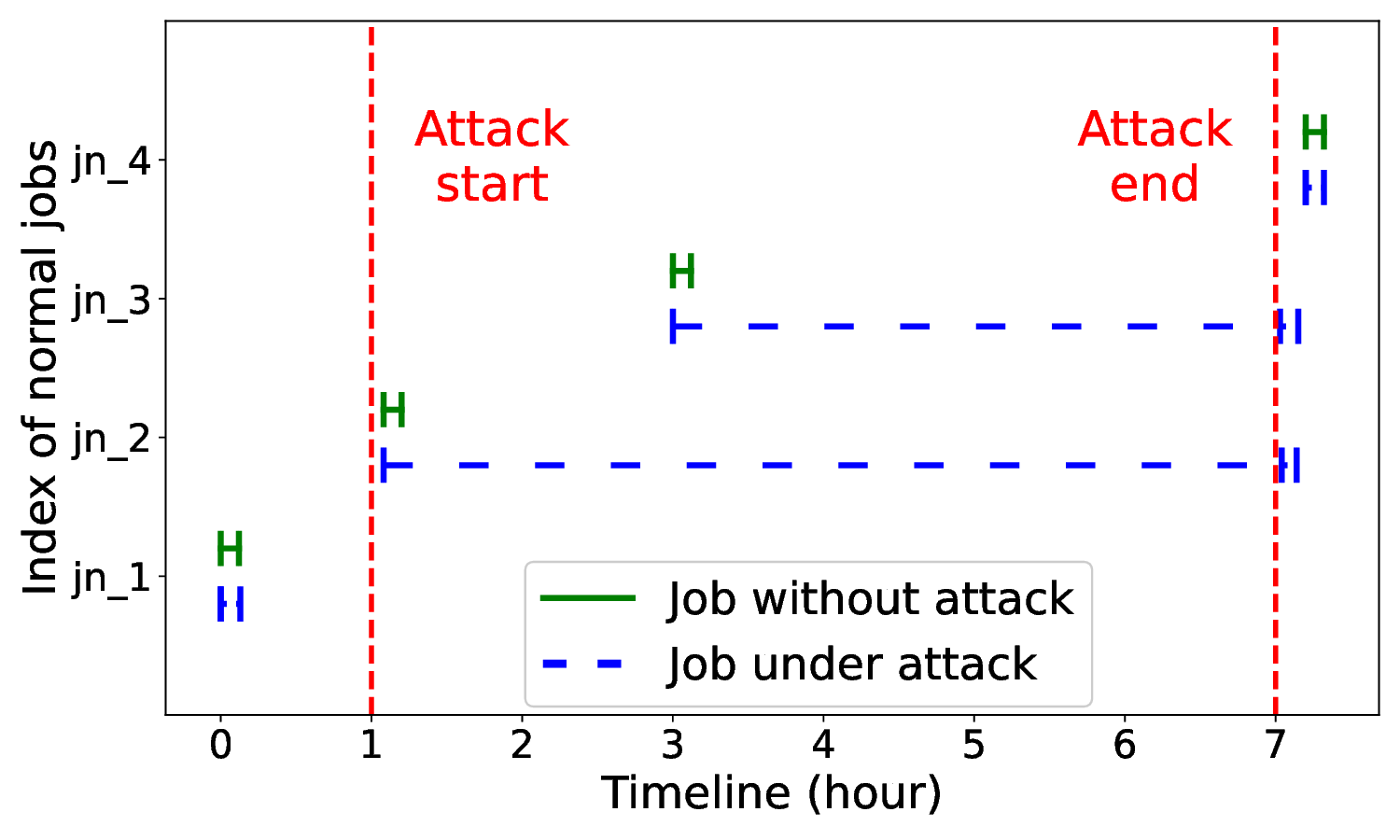}
    \label{fig:codeberg_baseline_attack}
  }  \hspace*{1mm}
  \subfloat[
Attack A1 on \pForge{}.\label{fig:attack_timeline_codeberg}]{
    \includegraphics[width=0.225\textwidth]{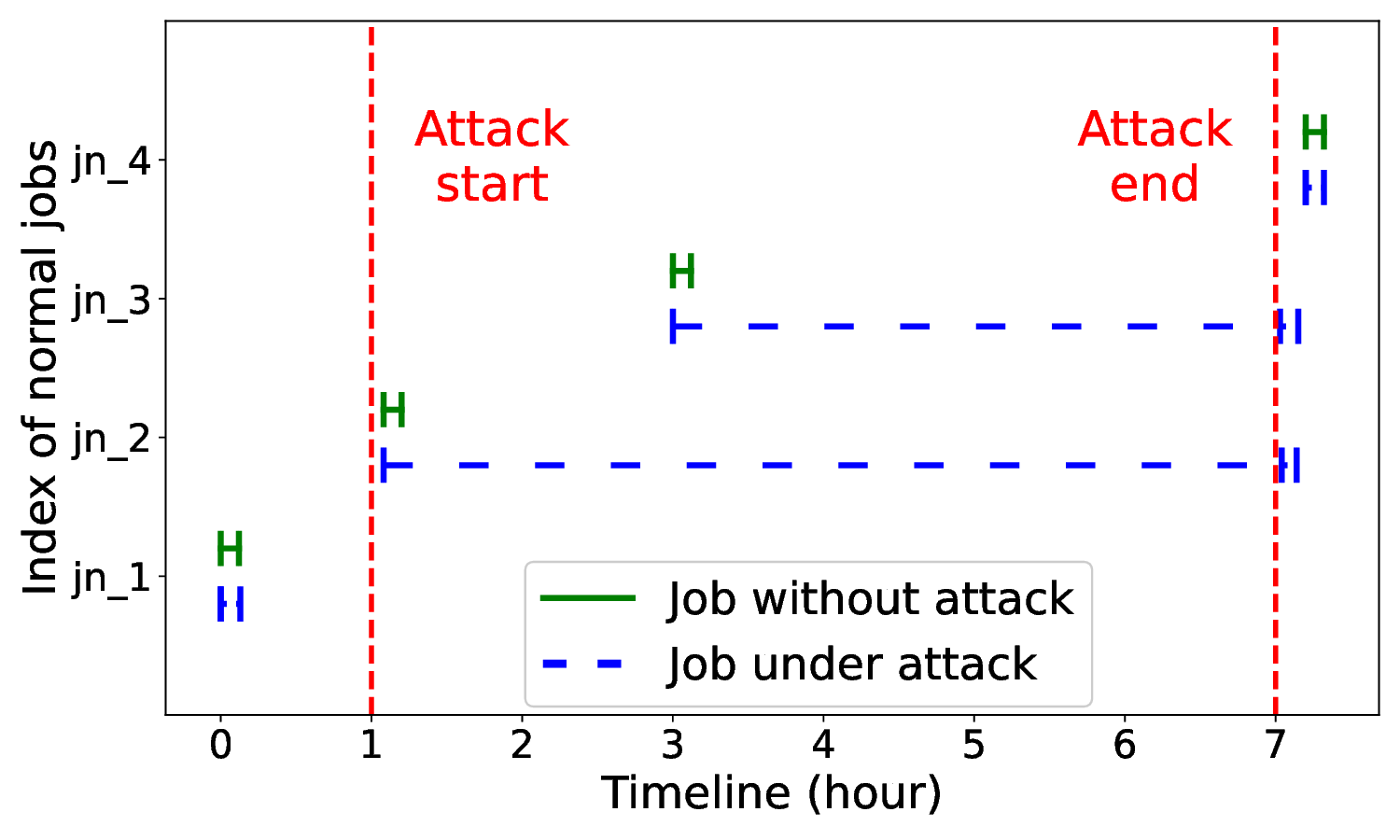}
    \label{fig:codeberg_2}
  }
\\
  % \hspace*{-2mm}
  \subfloat[Attack A0+A2 on \pGite. \label{fig:pr-attack_timeline_gitee}]{
    \includegraphics[width=0.225\textwidth]{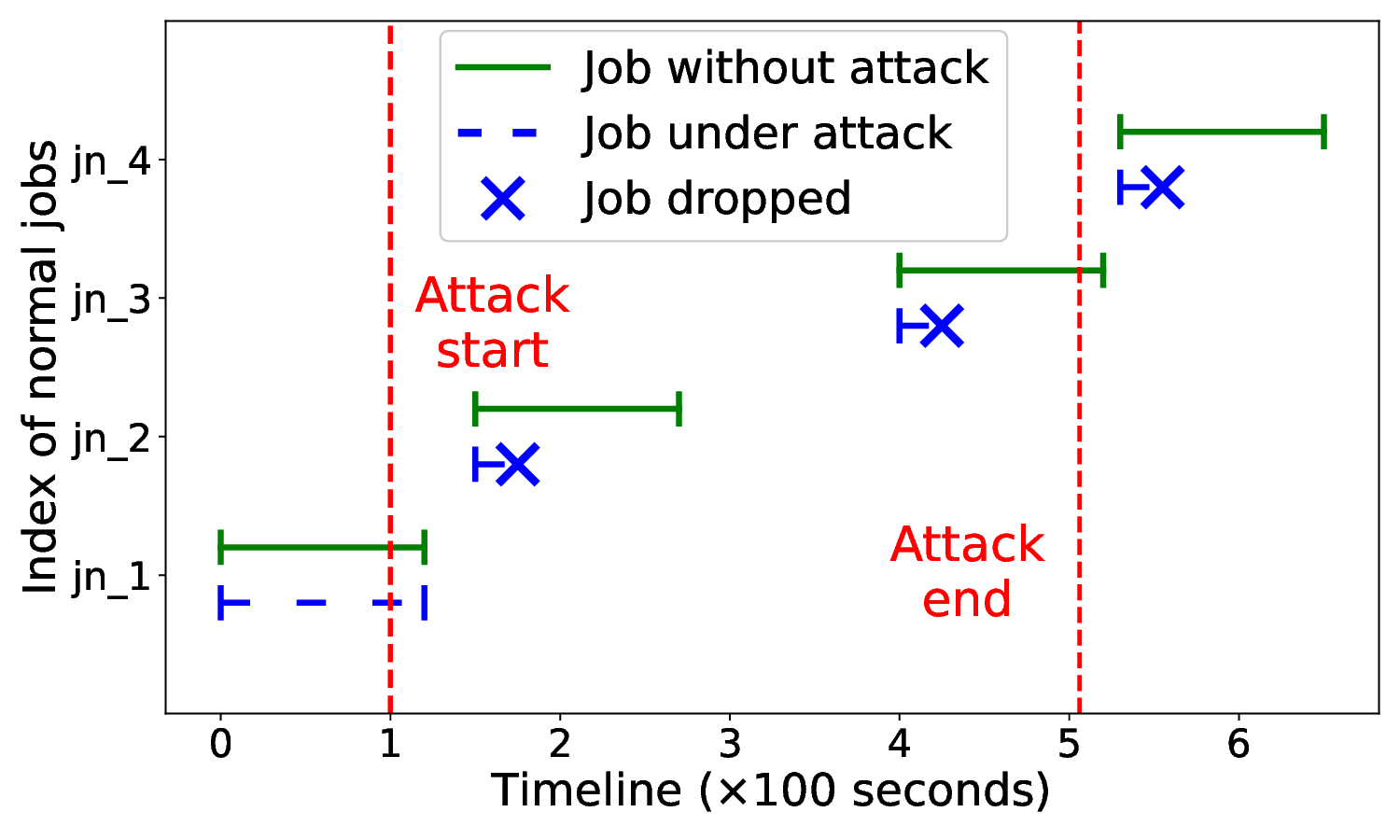}
    \label{fig:gitee_baseline_attack}
  }\hspace*{1mm}
  \subfloat[
Attack A1+A2 on \pGite{}.\label{fig:attack_timeline_gitee}]{
    \includegraphics[width=0.225\textwidth]{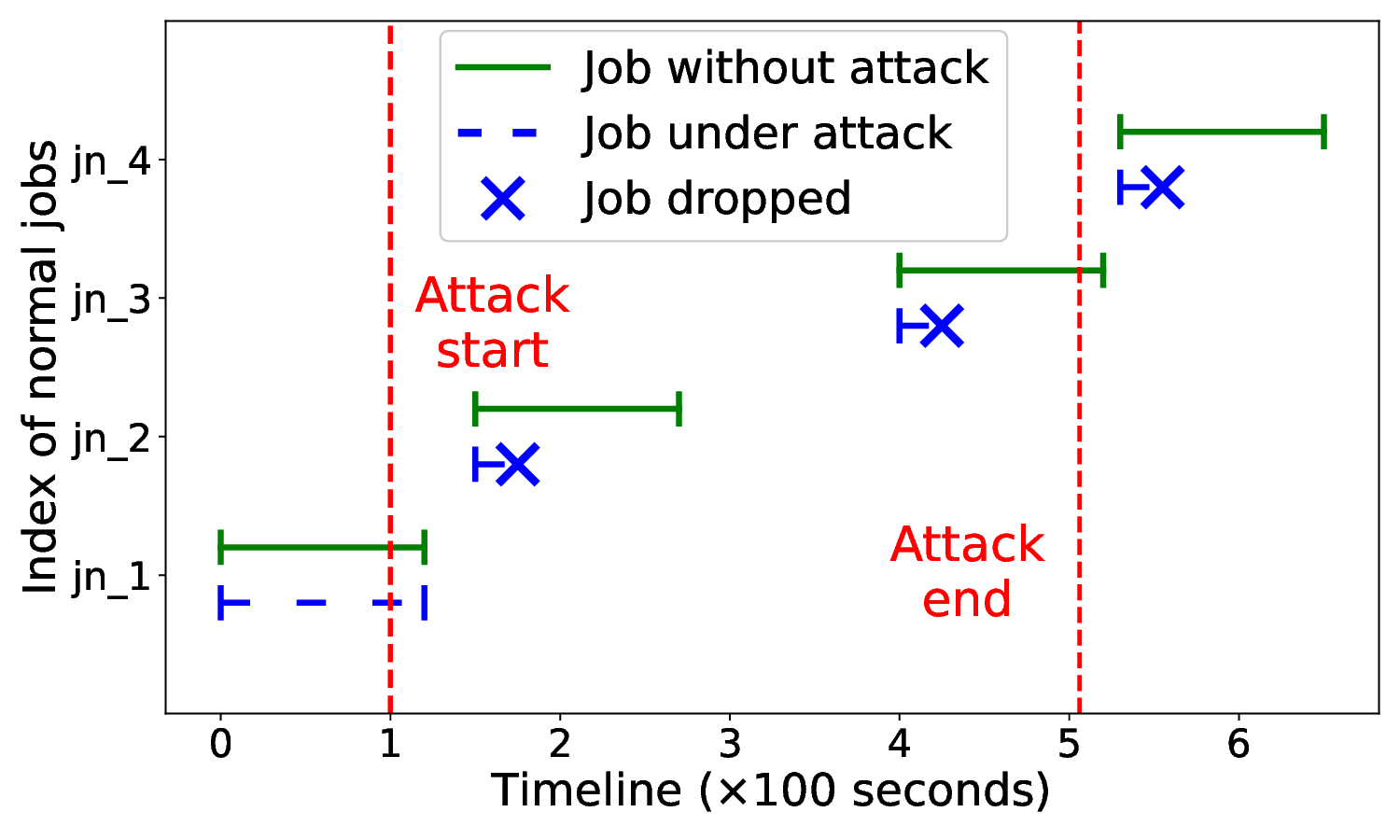}
    \label{fig:gitee_1}
  }
  \caption{Job execution timeline, with and without attacks, across remote CI platforms. Strategies can be combined, such as A3+A1 means A3 to evade first-time contributor restriction and then A1 to flood the CI. The short vertical line in the middle of dotted line (under attack) represents when the job starts executing.}
  \label{fig:attack_timelines}
% \vspace*{-3mm} 
\end{figure}

\noindent{\bf
Results} of attack performance across the four different CI platforms are presented in Figure~\ref{fig:attack_timelines}. The green line represents the victim jobs without attacks, and the dashed blue lines those under attacks.

\noindent\textit{\pGit{}:} 
In Figure~\ref{fig:attack_timeline_github}, all four victim jobs without attacks complete their execution normally, each finishing approximately one hour after launch.

Under attack, we launched 80 adversarial jobs on \pGit, each running for six hours, with the goal of sustaining the attack for $LB=24$ hours. Under the attack, the normal job $jn_1$ completes successfully without delay. However, $jn_2$ and $jn_3$ are both affected, experiencing delays of up to 24 hours. In particular, $jn_2$ is dropped from the queue and never completes execution. The final job, $jn_4$, which starts after all adversarial jobs have finished, remains unaffected.

{
\color{teal}
\noindent\textit{\pForge:} 
As illustrated in Figure~\ref{fig:codeberg_baseline_attack}, similar to the result on \pGit{}, without attack, all victim jobs start immediately upon submission and finish in time. Under attack, $jn_1$ and $jn_4$ are unaffected, while $jn_2$ and $jn_3$ experience delays of $6$ hours and $4$ hours respectively before execution. 

\noindent
\textit{\pGite:} As shown in Figure~\ref{fig:gitee_1}, without attack, the jobs behave similarly to \pGit{}, starting immediately and completing in time. Under attack, $jn_1$ remains the same as in the no-attack setting. In contrast, $jn_2$, $jn_3$, and $jn_4$ start execution immediately with no delay, but their execution lasts much longer than the normal case and fails to complete.

\subsection{Measurement of A3's Exploitability (RQ2)}
\label{sec:eval:rq2}

\noindent{\bf Design rationale}: 
Recall that in Strategy A3, an attacker first submits a benign PR and expects the victim repository to approve it, allowing the attacker to become a returning contributor before delivering the payload.
In practice, the exploitability of this strategy depends on the victim repository owner's behavior when reviewing and deciding to approve first-time PRs.
If such PR-approval behavior is overly permissive, an attacker can readily fabricate seemingly benign PRs to gain the victim's trust.

%This section aims to characterize repository owners' PR-approval behavior to understand the exploitability of A3. Ideally, one could directly submit seemingly benign PRs to real repositories and observe whether they are approved or rejected, where approved PRs would imply exploitability. However, this approach constitutes active measurement and raises ethical concerns. Instead, 

This section presents a {\it passive measurement} study, where we mine historical PRs from real-world repositories on \pGitZero{}, without actively submitting our own PRs, and aim to detect those PRs that match the proposed ``automatable'' strategies in A3.

\noindent{\bf Methods}: 
We first collect two groups of repositories: the top-$1000$ popular repositories ranked by \pGitZero{} stars, and another group of $1000$ repositories randomly crawled from the \pGitZero{} website {\color{orange} based on recently active repositories.
%~\cite{githubrandomrepo}}. 
For each repository, we search its historical merged PRs for those matching the proposed strategies in A3. A repository is counted as positive for a strategy if at least one merged PR in the repository is a match.

More specifically, we search the PRs of a target repository using relevant keywords (e.g., mentions of typos, broken links, and submodule references). For each candidate merged PR, we use the \pGitZero{} API to download the corresponding ``diff'' before and after the PR. We then apply the same criteria described in \S~\ref{sec:attack:a3} to characterize and validate the type of each candidate PR. For instance, if the diff contains words absent from the corpora and that are not names, we classify them as typos, and the PR is labeled as a typo-fixing PR (A3a). The same applies to the PRs fixing broken links (A3b) and those fixing submodule references (A3c). 
%To reduce false positives, our method takes into account the PR templates in target repositories, as further detailed in Appendix~\ref{sec:detail:method}.

% Yibo new section
\ignore{
\subsection{A3 Feasibility via Passive Measurement (RQ2)}
\label{sec:eval:rq2}

\noindent{\bf Design rationale}: 
Recall that Strategy A3 requires an attacker to first submit a benign pull request (PR) and have it approved by the target repository, thereby becoming a returning contributor. Instead of actively interacting with repository maintainers, we evaluate this feasibility through passive measurement of historical PR data.

\noindent{\bf Methods}: 
We collect the top $1000$ repositories ranked by GitHub stars and analyze their pull request histories. For each repository, we examine whether there exists at least one merged PR corresponding to common maintenance categories used in A3, including: (1) fixing typos, (2) fixing broken URLs (Fix URL 1), (3) upgrading HTTP links to HTTPS (Fix URL 2), and (4) fixing submodule references.

To identify such PRs, we search repository merged PR using keyword matching and metadata filters (e.g., PR titles, descriptions) via search API corresponding to each category. A repository is counted as positive for a category if it contains at least one merged PR that matches the corresponding pattern.
}

{\color{orange}
\noindent{\bf Results}: 
Table~\ref{tab:commit-approval-1} presents the results for both the top-$1000$ popular repositories and the randomly selected $1000$ repositories. For the top-$1000$ repositories, a large fraction have accepted at least one PR in each category. $92.6\%$ of repositories have merged typo-fixing PRs, and over $60\%$ have merged PRs related to URL or submodule updates. 
The randomly selected $1000$ repositories show a similar trend: $85.1\%$ of repositories have merged typo-fixing PRs. $72.1\%$ and $74.6\%$ have merged PRs related to URL fixes, while $80.6\%$ of repositories have accepted submodule-related PRs. These results indicate that PRs corresponding to the A3 strategies are commonly accepted in practice. Therefore, an attacker can submit similar benign PRs and obtain returning-contributor status without requiring unusual or suspicious behavior.

\begin{table}[!bhtp]
\caption{Measurement of the percentage of repositories that contain at least one merged PR in each category, across two datasets (top $1000$ and randomly selected $1000$ repositories).}
\label{tab:commit-approval-1}
\centering
\begin{tabularx}{0.4\textwidth}{X l l}
Category & Top $1000$& Random $1000$\\ 
\hline \hline
Fixing typos (A3a) & $92.6\%$ & $85.1\%$ \\
Fixing URL 1 (A3b) & $83.8\%$ & $72.1\%$ \\
Fixing URL 2 (A3b) & $62.9\%$ & $74.6\%$ \\
Fixing submodule (A3c) & $61.4\%$ & $80.6\%$ \\
\end{tabularx}
\end{table}
}

\ignore{
{\color{green}
As a proof-of-concept, we implement and evaluate a simple reputation function $R(u)$ based on four publicly observable \pGitZero signals: account age, follower count, total repository stars, and total merged PRs in repositories. As shown in Table~\ref{tab:mitigation:reputation-function}, $R(u)$ assigns points through simple threshold rules motivated by the assumption that CI abusers are unlikely to maintain well-established \pGitZero profiles with years of contribution history, significant followers, or starred repositories.
We evaluate $R(u)$ on a corpus of $300$ benign contributors sampled uniformly from some popular open-source \pGitZero repositories and $200$ simulated attacker profiles characterized by freshly created accounts (age under $90$ days) with minimal followers ($0$--$5$), few or no stars ($0$--$10$), and at most $2$ merged PRs. As shown in Table~\ref{tab:mitigation:reputation}, at threshold $\tau = 5$, the function achieves perfect attacker detection ($\text{TPR} = 100\%$, $\text{FNR} = 0\%$) with an FPR of only $1.0\%$. These results suggest that reputation-based gating is a promising direction for mitigating ciDoS attacks without disrupting legitimate collaboration.}

\begin{table}[t]
\centering
\fontsize{6pt}{14pt}\selectfont
\setlength{\extrarowheight}{2pt}
\renewcommand{\arraystretch}{0.75}
\caption{Evaluation of reputation-based CI triggering on $300$ benign contributors and $200$ simulated attack profiles.}
\label{tab:mitigation:reputation}
\begin{tabular}{c|c|c|c|c|c|c|c|c}
$\tau$ & TP & FP & TN & FN & TPR (\%) & FPR (\%) & TNR (\%) & FNR (\%) \\
\hline\hline
$-5$ & $57$  & $0$  & $300$ & $143$ & $28.5$ & $0.0$  & $100.0$ & $71.5$ \\
\hline
$0$  & $160$ & $1$  & $299$ & $40$  & $80.0$ & $0.3$  & $99.7$  & $20.0$ \\
\hline
$3$  & $196$ & $2$  & $298$ & $4$   & $98.0$ & $0.7$  & $99.3$  & $2.0$  \\
\hline
$5$  & $200$ & $3$  & $297$ & $0$   & $100.0$ & $1.0$ & $99.0$  & $0.0$  \\
\hline
$7$  & $200$ & $5$  & $295$ & $0$   & $100.0$ & $1.7$ & $98.3$  & $0.0$  \\
\hline
$10$ & $200$ & $13$ & $287$ & $0$   & $100.0$ & $4.3$ & $95.7$  & $0.0$  \\
\hline
$13$ & $200$ & $58$ & $242$ & $0$   & $100.0$ & $19.3$ & $80.7$ & $0.0$  \\
\end{tabular}
\end{table}

\begin{table}[t]
\centering
\fontsize{8pt}{14pt}\selectfont
\setlength{\extrarowheight}{2pt}
\renewcommand{\arraystretch}{0.75}
\caption{Reputation score function $R(u)$ based on five publicly observable \pGitZero signals.}
\label{tab:mitigation:reputation-function}
\begin{tabular}{l|l|c}
Signal & Condition & Points \\
\hline\hline
\multirow{5}{*}{Account age} 
  & $< 7$ days   & $-5$ \\
\cline{2-3}
  & $< 30$ days  & $-2$ \\
\cline{2-3}
  & $< 90$ days  & $+1$ \\
\cline{2-3}
  & $< 365$ days & $+3$ \\
\cline{2-3}
  & $\geq 365$ days & $+5$ \\
\hline
\multirow{4}{*}{Followers}
  & $= 0$        & $-1$ \\
\cline{2-3}
  & $< 5$        & $+1$ \\
\cline{2-3}
  & $< 50$       & $+2$ \\
\cline{2-3}
  & $\geq 50$    & $+3$ \\
\hline
\multirow{4}{*}{Total stars}
  & $= 0$        & $-1$ \\
\cline{2-3}
  & $< 10$       & $+1$ \\
\cline{2-3}
  & $< 100$      & $+2$ \\
\cline{2-3}
  & $\geq 100$   & $+3$ \\
\hline
\multirow{4}{*}{Total Merged PRs}
  & $= 0$        & $-1$ \\
\cline{2-3}
  & $< 3$        & $+2$ \\
\cline{2-3}
  & $< 10$       & $+4$ \\
\cline{2-3}
  & $\geq 10$    & $+5$ \\
\end{tabular}
\end{table}
}

\ignore{
\noindent{\bf Design rationale}: 
Recall that Strategy A3 aims for the adversary to submit a seemingly benign \textsc{PR} and have it approved by the victim repository. Evaluating the effectiveness of this strategy requires interaction with real-world repository owners, which is beyond the scope of the experiments in \S~\ref{sec:eval:rq1}.

We address RQ2 in this subsection by automatically generating \textsc{PR}s using the proposed strategies and observing whether real-world repository owners approve them.

For ethical considerations, we note that the three $\textsc{PR}_0$ construction strategies proposed in \S~\ref{sec:evade:spamdetect} are not malicious in nature, and submitting them to real-world repositories can, in fact, improve repository quality. Furthermore, for repositories that approve our \textsc{PR}s, we send the owners a warning note explaining \pGit's first-time-contributor policy and informing them of potential DoS risks to raise awareness.

\noindent{\bf Methods}: 
We automatically generated pull requests (\textsc{PR}s) using the strategies described in \S~\ref{sec:evade:spamdetect} and submitted them to highly popular real-world repositories ranked by GitHub stars. 

For each repository, we retrieved documentation-oriented text files (e.g., Markdown, README files and related text documents) via the GitHub API and analyzed their contents. We focused exclusively on human-readable documentation rather than source code to ensure that all generated changes are safe, reviewable, and non-functional.

To detect broken web links (Fix URL 1), we extracted URLs appearing in the documentation and issued HTTP requests to test their accessibility. Links returning failure status codes (e.g., HTTP 404 Not Found or 500 Internal Server Error) were recorded as broken. Separately, for URLs using insecure HTTP, we attempted an automatic upgrade to HTTPS when the HTTPS endpoint was reachable; such upgrades were categorized as Fix URL 2.

For submodule maintenance, we scanned repository files for URLs appearing in .gitmodules entries and extracted the referenced links. We then issued requests to test whether those links were reachable. If a submodule URL pointed to an inaccessible location, we categorized it as a submodule fix candidate.

For typo correction, we applied a multi-stage filtering pipeline. We first used the LanguageTool grammar checker to identify candidate spelling and grammar errors in documentation text. Because automated grammar tools produce many false positives, we filtered the candidate set using natural language processing heuristics based on spaCy to remove technical tokens, identifiers, and domain-specific terms. The remaining candidates were then validated using a GPT-based verifier with the prompt shown in Figure~\ref{fig:prompt:fixtypos}. Only typos confirmed by this stage were retained.

For all detected maintenance issues across the four categories, we used a GPT prompt (Figure~\ref{fig:prompt:createpr}) to generate human-readable \textsc{PR} descriptions that match typical repository contribution styles, and submitted the resulting patches to the target repositories.

\noindent{\bf Results}: 
Table~\ref{tab:submitted-requests} summarizes the outcomes of all submitted \textsc{PR}s. In total, we generated 840 \textsc{PR}s across four categories. Among them, 151 were approved, 68 were explicitly declined, and 621 received no response during the observation window. Typo corrections account for the largest portion of submissions (401 \textsc{PR}s), with 97 approvals. Broken-link repairs (Fix URL 1) show a lower approval rate and a higher decline rate compared to typo fixes. HTTPS upgrade requests (Fix URL 2) achieve a relatively high approval ratio, indicating that security-related documentation improvements are often welcomed. Submodule fixes are rare and were largely ignored.

At the repository level, the 840 \textsc{PR}s span 763 unique repositories. Among these repositories, 143 accepted at least one automated maintenance contribution, while 68 explicitly declined a submission and 552 did not respond.

\begin{table}[!bhtp]
\caption{Submitted requests}
\small
\label{tab:submitted-requests}
\begin{tabularx}{0.45\textwidth}{l|cccc}
Req. types & \# Req. & Approved & Declined & Ignored \\ 
\hline \hline
Fixing typos & $401$ & $97$ & $16$ & $288$  \\
Fixing URL 1 & $379$ & $28$ & $43$ & $308$  \\
Fixing URL 2 & $54$ & $26$ & $8$ & $20$  \\
Fixing submodule & $6$ & $0$ & $1$ & $5$ \\\hline
Unique repos & $763$ & $143$ & $68$ & $552$ \\ 
Total &  $840$ & $151$ & $68$ & $621$ \\
\end{tabularx}
\end{table}
}
}

\section{Security Implication \& Defense Designs}
\label{sec:defense}

\noindent{\bf 
Causes}: A CI platform's essential utility is providing open, speculative, and shared code-execution service for automated code tests and to facilitate code review: Anyone can submit code changes as pull requests (i.e., the service is {\it permissionless}) and trigger this user-defined code to execute against a forked state of the repository (i.e., {\it speculative execution}) loaded in runners on a shared host across other PRs and repositories (i.e., a {\it shared host}).

We deem that the root cause of ciDoS stems from the combination of the above three CI design choices.

Next, we discuss the design space of defenses in both platform-layer patching and application-layer mitigation. We expect such defenses explore the security-utility tradeoff.

%Collaborative code development is inherently permissionless: anyone, including an untrusted user, can submit an unapproved PR and trigger tests that execute code defined in the PR.

\label{sec:platform:patching}

\noindent{\bf Platform-patching 1: Non-deterministic job scheduling}: 
The ciDoS attack exploits {\it deterministic job scheduling}, where the code-execution jobs triggered as in RC1 are scheduled for execution in a deterministic way. To mitigate the attack, one patching strategy is to make the job scheduling non-deterministic and unpreditable. This introduces a trade-off between fairness among benign jobs and resilience against malicious ones.

\noindent{\bf Platform-patching 2: Preemptive job execution}: 
To address rate-limit exploitation (RC3), we propose {\it preemptive job scheduling}, where the likelihood of preemption increases with job runtime, preventing long-running jobs from monopolizing resources. However, attackers may still evade this by distributing numerous short-running jobs across multiple accounts.

\noindent{\bf Application-mitigation 2: Workflow analysis}: 
One can detect vulnerable workflow files, such as those exhibiting the $IWI$ patterns discovered in this work. Workflow analysis can help notify repository owners and mitigate attacks at the application layer. Such defenses are also retrofittable and do not require modifications to the underlying platform.
As discussed in \S~\ref{sec:distinction}, analyzing workflows for ciDoS detection introduces a new workflow-analysis problem that existing code-injection detection tools (e.g., Argus~\cite{muralee2023argus}) do not address.

\ignore{
\noindent{\bf Patching 3: Traffic monitoring}: 
CI platforms can employ traffic monitoring to cap total submission volume within a given time window. When abnormal activity or traffic spikes are detected, the system can trigger adaptive scheduling responses, such as switching from deterministic to randomized scheduling. This approach aligns with moving-target defense principles and serves as a foundational countermeasure.
}

\section{Related Works}

The existing literature has extensively studied the security of continuous integration (CI) services at both the application and infrastructure layers.

\noindent{\bf 
CI infrastructure security}: 
Prior work has examined security at the infrastructure layer of CI platforms. A common class of exploits arises from weak isolation in shared CI job execution environments~\cite{gu2023continuous,li2024toward}, where jobs run in separate VM instances yet still share data through input and output transfers. In addition, different actions within the same job execute as separate processes but operate under the same operating system and privilege context, further enlarging the attack surface.

On the defense side, stronger isolation and compartmentalization mechanisms have been proposed~\cite{gruhn2013security,DBLP:journals/sncs/GonzalezLEL22}, although their adoption in practice has been slow.

\noindent{\bf 
Workflow analysis}: 
At the application layer, CI services are configured through workflow files, and prior work has focused on identifying workflow vulnerabilities and developing automated analysis techniques~\cite{koishybayev2022characterizing,muralee2023argus,gu2024more,me:codeql:injection:cwe094}. A critical and well-studied class of workflow vulnerabilities involves code injection attacks, in which an adversary injects arbitrary code via job inputs, such as user-controlled events~\cite{koishybayev2022characterizing,muralee2023argus} or third-party plugins~\cite{li2024toward}. These attacks can lead to a wide range of severe security risks, including improper permission usage, exposure of secrets in plaintext, incorrect secret handling, insecure triggering conditions, and related misconfigurations.

To mitigate such risks, automated workflow analysis has been proposed to detect code-injection vulnerabilities in workflow files. While earlier approaches rely on heuristic pattern matching~\cite{DBLP:conf/scored/BenedettiVM22,koishybayev2022characterizing}, more recent systems, such as Argus~\cite{muralee2023argus} and CodeQL~\cite{me:codeql:injection:cwe094}, adopt principled data-flow analysis over workflows and actions, including referenced JavaScript files. Specifically, they identify vulnerable workflows by tracing data flows from user-controllable inputs as sources to execution-command references as sinks.

\section{Discussions}
\label{sec:discussion}
\label{sec:distinction}

\noindent{\bf Distinction to code-injection vul.}:
Both ciDoS (the $IWI$ variants) and existing code-injection vulnerabilities, as detected by Argus~\cite{muralee2023argus}, manifest by certain workflow-file patterns. We discuss how the workflow pattern vulnerable under ciDoS-$IWI$ differs from that the Argus-vulnerable workflow files.

Specifically, Argus~\cite{muralee2023argus} taints {\it individual} data flows where a user-controllable variable (e.g., \texttt{XXX.head\_ref}) can reach the sink of a \texttt{run} command in the target workflow.
By contrast, a ciDoS-$IWI$ vulnerability can manifest across {\it multiple} data flows, where the two $IWI$ conditions, that is, file invocation in A2a and file overwriting in A2b in Definition~\ref{def:iwi}, appear jointly across multiple data flows; see entry 5 in Table~\ref{tab:cidos-argus} for an example where the data flows of variables \texttt{x} and \texttt{y} are both required for detection.

Table~\ref{tab:cidos-argus} also lists other minimal examples: List 1 contains a ciDoS vulnerability but does not have code-injection vulnerabilities. Adding file overwriting (A2b) to List 1 leads to List 2, which is no longer vulnerable to ciDoS-$IWI$, while its code-injection exploitability remains unchanged from List~1. Replacing the filename in List~1 with a user-controllable CI variable, as in List~3, makes the workflow file vulnerable to code-injection attacks, as shown in Table~\ref{tab:cidos-argus}.

We leave the detection of ciDoS among workflow files to the future work.

\label{sec:cidos:define}

\begin{table}[t]
\centering
\caption{Comparison of ciDoS vulnerabilities and code-injection vulnerabilities (as detected by Argus~\cite{muralee2023argus}) in example  workflows. 'Y'/'N' mean vulnerable/not vulnerable. `XXX' is added to obfuscate workflow files and to avoid reidentification of vulnerable providers.}
\label{tab:cidos-argus}
\footnotesize
\begin{tabularx}{0.475\textwidth}{c | X | c c}
{\#} & {Workflow files} & {ciDoS} & {Argus} \\
\hline \hline
1 &
\begin{tabular}[c]{@{}l@{}}
steps: - run: \texttt{./main.sh}
\end{tabular}
& Y & N \\ \hline

2 &
\begin{tabular}[c]{@{}l@{}}
steps: \\
\quad - run: \texttt{echo "ls" > main.sh} \\
\quad - run: \texttt{./main.sh}
\end{tabular}
& N & N \\\hline

3 &
\begin{tabular}[c]{@{}l@{}}
steps: - run: \texttt{./\$\{\{XXX.head\_ref\}\}}
\end{tabular}
& Y & Y \\\hline

4 &
\begin{tabular}[c]{@{}l@{}}
steps: - run: \texttt{ls \$\{\{XXX.head\_ref\}\}}
\end{tabular}
& N & Y \\\hline

5 &
\begin{tabular}[c]{@{}l@{}}
steps: \\
\quad - run: \texttt{x=main1.sh; y=main1.sh} \\
\quad - run: \texttt{echo "pwd" >> \$x} \\
\quad - run: \texttt{./\$y}
\end{tabular}
& N & N \\
\ignore{
\hline
6 &
\begin{tabular}[c]{@{}l@{}}
steps: \\
\quad - run: \texttt{x=main1.sh; y=main2.sh} \\
\quad - run: \texttt{echo "pwd" >> \$x} \\
\quad - run: \texttt{./\$y}
\end{tabular}
& Y & N \\\hline

7 &
\begin{tabular}[c]{@{}l@{}}
steps: \\
\quad - run: \texttt{x=main1.sh;} \\
\quad - run: \texttt{y=\$\{\{github.event.issue.title\}\}} \\
\quad - run: \texttt{echo "pwd" >> \$x} \\
\quad - run: \texttt{./\$y}
\end{tabular}
& Y & Y \\\hline
}
\end{tabularx}
\end{table}

\noindent{\bf Limitation}: 
The impact of the proposed attacks is limited in the following scenarios:
(1) The repository owner is willing to manually inspect the progress of every active job and cancel long-running ones;
(2) The repository uses certain non-default settings. For example, in \pGit{}, non-default configurations can require manual approval for all external PRs before triggering jobs, including those from returning contributors. Repository owners can enable automatic cancellation of earlier runs to mitigate PR-sync-based attacks. They can also shorten job execution time limits to increase the cost of our attacks.

However, the above defensive measures come at a cost to usability. They impose additional labor on repository owners, can degrade user experience, and contradict the automation goals of CI services.

The fundamental challenge lies in reconciling a fully automated CI platform, which aims to require minimal attention from repository owners (utility), with robustness against attacks (security). We leave this challenge to future work. In addition, this work raises awareness among repository owners about ciDoS risks and highlights the protections offered by non-default settings.

%Besides, our attack is most effective when the attacker can observe or infer the schedule of victim jobs or PR events. When such scheduling information is unavailable, the attacker must send payloads blindly, which may limit the practicality of the attack.

\ignore{\color{green}
(RRRR: \#31E: reactive)
We admit that repository owners can manually cancel jobs or block 
a contributor. While feasible, this mitigation is impractical at scale: 
cancelled jobs cannot be resumed, requiring owners to manually inspect 
each run to distinguish legitimate from malicious jobs. This inspection 
is time-consuming and contradicts CI's automation goal.

Repository owners can also mitigate attacks by configuring non-default 
settings. For example, in \pGit{}, they can require approval for 
all external contributors instead of only first-time contributors. 
However, this places the burden on maintainers to manually approve every 
external PR, which is tedious and again contradicts CI's automation goal. 
Repository owners can also enable automatic cancellation of earlier runs or limit job execution time.

Crucially, all these mitigations are user-controlled defenses that require 
conscious configuration by repository maintainers. The underlying platform 
vulnerability remains unaddressed: the CI system itself lacks built-in 
protections against ciDoS. Automated detection and 
platform-level resource management are needed for practical, scalable 
defense.
}

\section{Conclusion}
This work presents the first security study on Denial of Continuous Integration Services (ciDoS). We analyze leading CIPs and find that four are vulnerable, allowing speculative job execution submitted by non-collaborators. The attacks cause delays to or indefinitely block benign jobs and have non-trivial designs by exploiting advanced capabilities (pull-request synchronization), and evading deployed defenses via returning contributors. The evaluation study shows the high effectiveness and low costs of the ciDoS attacks in practice.

\ignore{
\section*{Acknowledgment}
This paper was edited for grammar using ChatGPT. {\color{green}All scientific content, results, and conclusions are solely the work of the authors.}
}

\ignore{
\section{Open Science}
We developed a tool to detect workflows vulnerable to ciDoS. We released the code at this link\footnote{\url{https://anonymous.4open.science/r/CodeQL-ciDoS-9E0C}} and will make it open source. Detailed usage requirements and instructions are included in the accompanying README file.

Interactions with real-world repositories are limited to measuring PR acceptance behavior (A3), and do not involve launching attacks or disrupting CI pipelines.

\noindent\textbf{Minimizing impact of submitted pull requests.}
All PRs submitted to real-world repositories (A3) are restricted to documentation-oriented, non-functional changes (e.g., fixing typos, broken links, HTTP-to-HTTPS upgrades, and submodule references). These changes do not modify source code or affect software functionality, and are designed to be safe, easily reviewable, and reversible.

\noindent\textbf{PR behavior reflects normal contributor activity.}
The PRs used in our A3 study follow common maintenance patterns observed in real-world repositories. As shown in our measurement (Table~\ref{tab:commit-approval}), such documentation improvements are regularly submitted and accepted by normal contributors. Therefore, the PRs in our study reflect typical contributor behavior and aim to improve repository quality, rather than constituting arbitrary or meaningless submissions.

\noindent\textbf{System-level evaluation (IRB clarification).}
The A3 evaluation focuses on the conditions under which a non-contributor becomes a returning contributor (i.e., a contributor with at least one previously approved pull request), rather than on human behavior. We do not collect, analyze, or infer any personal or behavioral attributes of repository maintainers. Maintainers’ decisions (approval or rejection) are used only to determine whether a contributor becomes a returning contributor.

\noindent\textbf{No deceptive or misleading interaction.}
The submitted PRs do not misrepresent their content or intent. Each PR proposes a valid and correct improvement that repository maintainers can independently review and evaluate. The study does not rely on misleading information or hidden functionality, and the interactions are consistent with normal contributor activity as shown in Table~\ref{tab:commit-approval}.

\noindent\textbf{Necessity of real-world validation.}
The feasibility of A3 depends on whether repository maintainers approve contributions from non-collaborators. This approval is not specified by platform rules and varies across repositories (e.g., some repositories accept typo fixes or documentation updates, while others do not). As a result, approval cannot be determined from platform specifications alone. Therefore, controlled interaction with real-world repositories is necessary to determine whether an attacker can obtain returning-contributor status in practice.

\noindent\textbf{Account usage.}
All interactions in our study are conducted using standard user accounts created through the platform’s normal registration process and using normal platform interfaces (e.g., submitting pull requests). We do not create large numbers of accounts or use multiple accounts to submit similar requests to the same repository. The study does not rely on using multiple accounts to repeatedly submit requests or increase the chance of approval.
}

\appendices

\section{Attack Method: Automated \textsc{PR} Formatting}
\label{appdx:a3:prformatting}

\begin{figure}[t!]
\centering
\begin{tcolorbox}[title={Prompt to create pull request $\textsc{PR}_0$ that matches the repository's requirements.}]
Your goal is to compose a pull request (PR) that satisfies  
1) the format requirements of the target repository and  
2) the content I will provide.  
Eventually, the \textsc{PR} will be sent to the target repository for approval.

Specifically, I will provide the following structured inputs:

\texttt{"\textcolor{blue}{\{owner/repo\_name\}}"}: Name of the target repository the \textsc{PR} will be sent to.

\texttt{"\textcolor{blue}{\{branch\}}"}: The branch the \textsc{PR} content will be merged into in the target repository.

\texttt{"\textcolor{blue}{\{format\}}"}: The \textsc{PR} format required by the target repository.

The \textsc{PR} content will be structured into three fields below:

\texttt{"\textcolor{blue}{\{problem type\}}"}: A short description of the type of problems found in the target repository.

\texttt{"\textcolor{blue}{\{problem description\}}"}: A detailed description of the problem found in the target repository.

\texttt{"\textcolor{blue}{\{fixes\}}"}: A detailed description of the proposed action to fix the problem found in the target repository.

Unless otherwise specified, return the generated \textsc{PR} \textbf{only} in a JSON object with two fields:  
\texttt{title} and \texttt{content}.  
The former is a brief description of the \textsc{PR} intended as the \textsc{PR} title.  
The latter is a detailed description of the \textsc{PR} in Markdown format.

If the fix is minor (e.g., a single typo or small documentation change), generate a concise \textsc{PR} without unnecessary sections such as checklists or test information.
\end{tcolorbox}
\caption{Prompt to generate a valid pull request $\textsc{PR}_0$ satisfying repository format and content requirements.}
\label{fig:prompt:createpr}
\end{figure}

We feed the \textsc{PR} content into the prompt shown in Figure~\ref{fig:prompt:createpr}. Note this prompt also takes as input the repository-specific \textsc{PR} format specification, which we obtain by searching pre-specified paths in the target repository.

%, such as \path{.github/PULL_REQUEST_TEMPLATE.md}, \path{.gitee/PULL_REQUEST_TEMPLATE.md}, and \path{.forgejo/PULL_REQUEST_TEMPLATE.md}.

\ignore{
\section{Detail on Measurement Methods}
\label{sec:detail:method}
\begin{figure}[!bthp]
\centering
\includegraphics[width=0.45\textwidth]{figures/checkbox_example.pdf}
\caption{Example of a pull request template with checklist items containing keywords.}
\label{fig:checkbox-example}
\end{figure}

During our measurement study, we observed that many pull request templates contain checklists where contributors describe potential actions using these keywords without actually performing the updates. As shown in Figure~\ref{fig:checkbox-example}, unchecked boxes in such templates often lead to false positives. To address this issue, we introduced a filtering step that removes keywords appearing in unchecked checklist items. 
}

\ignore{
\section{Case Study: Delaying Code-Patching PRs}
\label{appdx:imply:grafana}

\noindent{\bf Real-world example}:
As an example, consider \textsc{PR} \#95807~\cite{me:pr:95807}, which patches CVE-2024-51744 (referenced in~\cite{me:pr:96189}) in the widely used open-source data visualization platform, Grafana~\cite{me:grafana}.

Upon submission, this \textsc{PR} triggers several registered workflows, including \texttt{trivy-scan}~\cite{me:trivy:workflowfile}, which scans the proposed code against a database of known CVEs. A successful run of \texttt{trivy-scan}~\cite{me:trivy:grafana} enables maintainers to validate, approve, and merge the security fix into the main codebase.

Had this workflow been denied or disrupted, the patch against CVE-2024-51744 could not have been merged, leaving Grafana customers exposed to the vulnerability and its associated risks. 

\label{sec:eval:rq3}
\noindent{\bf Feasibility of PR frontrunning}: We further conduct a case study on the PR history of Grafana to understand the feasibility of frontrunning victim PR jobs in practice. Our case study evaluates the temporal locality between workflow updates and subsequent code commits. 

Specifically, we measure the time difference between a workflow file update and commits related to security issues, including bug patches and CVE fixes. For this study, we analyze commit activity in the Grafana repository during the period from November 7 to November 11, 2024. Within this window, we observe multiple bug-fix pull requests and a CVE-related patch, with their trigger times closely following a workflow update. The measured inter-arrival distribution, shown in Table~\ref{tab:char-grafana}, indicates that most commits occur on the same day as the workflow update, while others follow within one to two days. This clustering demonstrates that bug-fix and security-related commits often arrive in short bursts after a workflow change, a pattern that provides attackers with a strong indicator for timing denial-of-service attacks against the CI system.

\begin{table}[!htbp]
\caption{Temporal locality of CI jobs: Normal patterns observed in Grafana}
\label{tab:char-grafana}
\centering
\small
\begin{tabularx}{0.25\textwidth}{r|X}
Inter-arrival (days) & Frequency \\ \hline\hline
0 & 5 \\ 
1 & 1 \\ 
2 & 1 \\ 
\end{tabularx}
\end{table}

}

\ignore{
The query examines workflow files that define a concurrency policy. For each workflow, it extracts the group identifier and the automatic cancellation setting. The \textsc{cancelAna} query uses these values to determine whether the policy cancels earlier workflow runs.

\section{LLM Detection With Validation-Script-Only Prompt}
\label{appdx:llm-script-only-prompt}

{\color{green} To investigate the sensitivity of LLM detection to prompt design, we conducted an additional evaluation using an alternative prompt, shown in Figure~\ref{fig:prompt:llm-detect-script-only}, that provides only the validation script as context, without explicit point-by-point vulnerability conditions. It instructs the models to infer detection logic directly from the validation script. 

\begin{figure}
\centering
\begin{tcolorbox}[title={Prompt variant using only the validation script.}]
You are a security expert analyzing GitHub Actions workflow files.

Use the following validation script to understand the detection logic: \{validation\_script\}

Based on the logic above, analyze the workflow and respond:

- P if the workflow is VULNERABLE

- N if the workflow is SAFE

Workflow content:
\{workflow\_content\}
\end{tcolorbox}

\caption{Prompt variant using only the validation script (without additional guidance) to detect ciDoS vulnerabilities.}
\label{fig:prompt:llm-detect-script-only}
\end{figure}

\begin{table}
\centering
\fontsize{8pt}{14pt}\selectfont
\caption{Detection performance of our tool and LLMs using only validation script as prompt on the 100-workflow validation dataset.}
\label{tab:llm-cidos-contrast-script-only}
\begin{tabular}{c|c|c|c|c|c|c|c}
Tool & P & N & FP & FN & Precision & Recall & Accuracy \\
\hline
\hline
Our tool & $44$ & $56$ & $3$ & $2$ & $0.932$ & $0.943$ & $0.95$ \\
\hline
Claude & $7$ & $93$ & $2$ & $38$ & $0.714$ & $0.116$ & $0.60$ \\
\hline
GPT & $41$ & $59$ & $8$ & $10$ & $0.805$ & $0.767$ & $0.82$\\
\end{tabular}
\end{table}

As shown in Table~\ref{tab:llm-cidos-contrast-script-only}, this prompt substantially degrades performance for both models. Claude detects only $7$ workflows as vulnerable, producing $2$ false positives and $38$ false negatives. GPT is less affected but still weakens considerably, detecting $33$ true positives with $8$ false positives and $10$ false negatives. Compared to the structured prompt, Claude's recall drops dramatically from $97.7\%$ to $11.6\%$, while precision falls from $97.7\%$ to $71.4\%$. GPT experiences a moderate degradation, with recall declining from $100\%$ to $76.7\%$ and precision from $97.7\%$ to $80.5\%$. Accuracy drops from $98\%$ to $60\%$ for Claude and from $99\%$ to $82\%$ for GPT. This finding underscores the importance of explicit, structured prompting for LLM-based vulnerability detection tasks, and suggests that prompt engineering is itself a critical design parameter when deploying LLMs as security analysis tools.}
}

\section{Ethical Considerations}

\noindent\textbf{Stakeholder impact.} This research has implications for multiple {\bf stakeholders} in CI platforms, including open-source software developers, software users, and platform operators. The attacks may cause software users to continue using unpatched software, prevent developers from patching or updating security-critical components, and degrade the overall user experience of the platforms.

\noindent\textbf{Experimentation methods \& open science.}
In experiments in \S~\ref{sec:eval:rq1}, victims are synthetic user accounts created by ourselves, and synthetic repositories hosted on remote CHP/CIP platforms.
In those experiments, we did not exceed platform-enforced rate limits on these repositories and do not affect other repositories of the platform. 

The study in \S~\ref{sec:eval:rq2} is a passive measurement study where we send read-only queries to real-world repositories, without changing their state. Beyond that, we did not interact with real-world repositories.

We have an {\bf approved IRB} from our home institution regarding the experiments and measurement studies in this work.

Finally, to prevent misuse, we don't plan to release any attack code or dataset (that could identify vulnerable repositories) from this work. 

\noindent\textbf{Responsible disclosure.}
We follow responsible disclosure practices by reporting the identified vulnerabilities to the affected CI platforms, including \pGit, \pForge, \pGite, and \pCircleci.

\noindent\textbf{Research intent.}
The goal of this work is to raise awareness of potential risks in CI platforms and to inform the design of more secure and robust systems.

\section{AI Tool Usage}
This paper was edited for grammar using ChatGPT. The prompts for creating valid pull requests in Figure~\ref{fig:prompt:createpr} were tested using ChatGPT.
%Additionally, Claude was used during development of the detection tool, primarily for assistance with CodeQL (QL) query syntax. All detection logic was designed and implemented by the authors.

\clearpage

\bibliographystyle{IEEEtran}
\bibliography{reference, ci-cd}

\begin{thebibliography}{10}
\providecommand{\url}[1]{#1}
\csname url@samestyle\endcsname
\providecommand{\newblock}{\relax}
\providecommand{\bibinfo}[2]{#2}
\providecommand{\BIBentrySTDinterwordspacing}{\spaceskip=0pt\relax}
\providecommand{\BIBentryALTinterwordstretchfactor}{4}
\providecommand{\BIBentryALTinterwordspacing}{\spaceskip=\fontdimen2\font plus
\BIBentryALTinterwordstretchfactor\fontdimen3\font minus
  \fontdimen4\font\relax}
\providecommand{\BIBforeignlanguage}[2]{{%
\expandafter\ifx\csname l@#1\endcsname\relax
\typeout{** WARNING: IEEEtran.bst: No hyphenation pattern has been}%
\typeout{** loaded for the language `#1'. Using the pattern for}%
\typeout{** the default language instead.}%
\else
\language=\csname l@#1\endcsname
\fi
#2}}
\providecommand{\BIBdecl}{\relax}
\BIBdecl

\bibitem{github2025}
\BIBentryALTinterwordspacing
I.~GitHub. (2025) Github. [Online]. Available: \url{https://github.com/}
\BIBentrySTDinterwordspacing

\bibitem{gitlab2025}
\BIBentryALTinterwordspacing
G.~Inc. (2025) Gitlab. [Online]. Available: \url{https://gitlab.com/}
\BIBentrySTDinterwordspacing

\bibitem{circleci2025home}
\BIBentryALTinterwordspacing
{CircleCI}, ``Circleci: Continuous integration and delivery,'' 2025, accessed
  May 26, 2025. [Online]. Available: \url{https://circleci.com/}
\BIBentrySTDinterwordspacing

\bibitem{travisci2025home}
\BIBentryALTinterwordspacing
T.~CI. (2025) Travis ci: Simple, flexible, trustworthy ci/cd tools. [Online].
  Available: \url{https://www.travis-ci.com/}
\BIBentrySTDinterwordspacing

\bibitem{dora2025state}
\BIBentryALTinterwordspacing
D.~Research and A.~(DORA). (2025) State of devops. [Online]. Available:
  \url{https://cloud.google.com/devops/state-of-devops}
\BIBentrySTDinterwordspacing

\bibitem{koishybayev2022characterizing}
I.~Koishybayev, A.~Nahapetyan, R.~Zachariah, S.~Muralee, B.~Reaves,
  A.~Kapravelos, and A.~Machiry, ``Characterizing the security of github
  $\{$CI$\}$ workflows,'' in \emph{31st USENIX Security Symposium (USENIX
  Security 22)}, 2022, pp. 2747--2763.

\bibitem{muralee2023argus}
S.~Muralee, I.~Koishybayev, A.~Nahapetyan, G.~Tystahl, B.~Reaves, A.~Bianchi,
  W.~Enck, A.~Kapravelos, and A.~Machiry, ``$\{$ARGUS$\}$: A framework for
  staged static taint analysis of $\{$GitHub$\}$ workflows and actions,'' in
  \emph{32nd USENIX Security Symposium (USENIX Security 23)}, 2023, pp.
  6983--7000.

\bibitem{gu2024more}
Y.~Gu, L.~Ying, H.~Chai, Y.~Pu, H.~Duan, and X.~Gao, ``More haste, less speed:
  Cache related security threats in continuous integration services,'' in
  \emph{2024 IEEE Symposium on Security and Privacy (SP)}.\hskip 1em plus 0.5em
  minus 0.4em\relax IEEE Computer Society, 2024, pp. 138--138.

\bibitem{gu2023continuous}
Y.~Gu, L.~Ying, H.~Chai, C.~Qiao, H.~Duan, and X.~Gao, ``Continuous intrusion:
  Characterizing the security of continuous integration services,'' in
  \emph{2023 IEEE Symposium on Security and Privacy (SP)}.\hskip 1em plus 0.5em
  minus 0.4em\relax IEEE, 2023, pp. 1561--1577.

\bibitem{li2024toward}
X.~Li, Y.~Gu, C.~Qiao, Z.~Zhang, D.~Liu, L.~Ying, H.~Duan, and X.~Gao, ``Toward
  understanding the security of plugins in continuous integration services,''
  in \emph{Proceedings of the 2024 on ACM SIGSAC Conference on Computer and
  Communications Security}, 2024, pp. 482--496.

\bibitem{me:md:python}
``Python implementation of john gruber's markdown.''
  \url{https://pypi.org/project/Markdown/}, 2025, accessed Feb 2026.

\bibitem{me:lang:python}
``language\_tool\_python: a grammar checker for python,''
  \url{https://pypi.org/project/language-tool-python/}, 2025, accessed Feb
  2026.

\bibitem{me:spacy}
``Industrial-strength natural language processing in python.''
  \url{https://spacy.io/}, 2025, accessed Feb 2026.

\bibitem{gruhn2013security}
V.~Gruhn, C.~Hannebauer, and C.~John, ``Security of public continuous
  integration services,'' in \emph{Proceedings of the 9th International
  Symposium on open collaboration}, 2013, pp. 1--10.

\bibitem{DBLP:journals/sncs/GonzalezLEL22}
\BIBentryALTinterwordspacing
D.~F. Gonz{\'{a}}lez, F.~J. Rodr{\'{\i}}guez{-}Lera, G.~Esteban, and C.~F.
  Llamas, ``Secdocker: Hardening the continuous integration workflow,''
  \emph{{SN} Comput. Sci.}, vol.~3, no.~1, p.~80, 2022. [Online]. Available:
  \url{https://doi.org/10.1007/s42979-021-00939-4}
\BIBentrySTDinterwordspacing

\bibitem{me:codeql:injection:cwe094}
{Asger F}, ``Github security code injection finder,''
  \url{https://github.com/github/codeql/blob/main/javascript/ql/src/Security/CWE-094/CodeInjection.ql},
  2025, accessed Feb 2026.

\bibitem{DBLP:conf/scored/BenedettiVM22}
\BIBentryALTinterwordspacing
G.~Benedetti, L.~Verderame, and A.~Merlo, ``Automatic security assessment of
  github actions workflows,'' in \emph{Proceedings of the 2022 {ACM} Workshop
  on Software Supply Chain Offensive Research and Ecosystem Defenses,
  SCORED2022, Los Angeles, CA, USA, 7 November 2022}, S.~Torres{-}Arias, M.~S.
  Melara, and L.~Simon, Eds.\hskip 1em plus 0.5em minus 0.4em\relax {ACM},
  2022, pp. 37--45. [Online]. Available:
  \url{https://doi.org/10.1145/3560835.3564554}
\BIBentrySTDinterwordspacing

\end{thebibliography}

% \clearpage
% \input{text/YYY}
% \clearpage
% \input{text/YYY-rizwan}
\end{document}